\documentclass[11pt]{article}
\usepackage[journal=jcap,stage=submission,logging=stdout]{jsty3-author}
\AtBeginDocument{\nolinenumbers}          
\DraftwatermarkOptions{stamp=false}       

\usepackage{bm}
\usepackage[T1]{fontenc}
\usepackage{graphicx}
\usepackage{float}
\usepackage[dvipsnames]{xcolor}
\usepackage{amsmath}
\usepackage{amssymb}
\usepackage{nicefrac}
\usepackage{comment}
\usepackage{lineno}
\usepackage[normalem]{ulem}
\usepackage{footnote}
\usepackage{dsfont}
\usepackage{enumitem}
\usepackage{bbold}
\usepackage{bm}
\usepackage{booktabs}
\providecommand{\tabularnewline}{\\}

\definecolor{darkblue}{rgb}{0.0, 0.0, 0.55}
\definecolor{darkred}{rgb}{0.55, 0.0, 0.0}
\definecolor{darkviolet}{rgb}{0.2,0,0.2}
\definecolor{ForestGreen}{rgb}{0.13, 0.55, 0.13}
\definecolor{orange}{rgb}{1.0, 0.5, 0.0}
\definecolor{alizarin}{rgb}{0.82, 0.1, 0.26}
\definecolor{brilliantlavender}{rgb}{0.96, 0.73, 1.0}

\usepackage{hyperref}
\hypersetup{
	colorlinks=true,
	linkcolor=darkblue,
	citecolor= blue,   
	filecolor=blue,      
	urlcolor=magenta,
	pdftitle={Overleaf Example},
	pdfpagemode=FullScreen,
}

\title{From galaxy to PDF shapes: Systematics in the joint weak lensing – galaxy clustering PDF}

\author{a}{Lina Castiblanco}{l.castiblanco@uni-bielefeld.de}{0000-0002-2324-7335}
\author{a}{David Gebauer}{david.gebauer@uni-bielefeld.de}{0009-0002-2889-3704}
\author{b}{Carolyn Mill}{carolyn.mill@hotmail.com}{0009-0005-6147-8555}
\author{a}{Cora Uhlemann}{cora.uhlemann@uni-bielefeld.de}{0000-0001-7831-1579}
\author{c,d}{Oliver Friedrich}{oliver.friedrich@physik.lmu.de}{0000-0001-6120-4988}
\affiliation{a}{Fakultät für Physik, Universität Bielefeld, Postfach 100131, 33501 Bielefeld, Germany}
\affiliation{b}{School of Mathematics, Statistics and Physics, Newcastle University, Herschel Building, NE1 7RU Newcastle-upon-Tyne, U.K.}
\affiliation{c}{Universitäts-Sternwarte, Fakultät für Physik, Ludwig-Maximilians Universität München, Scheinerstr. 1, 81679 München, Germany}
\affiliation{d}{Excellence Cluster ORIGINS, Boltzmannstr.\ 2, 85748 Garching, Germany}

\abstract{\setlength{\rightskip}{0pt}
	One-point statistics capture key non-Gaussian information from weak lensing, and their combination with galaxy clustering offers a powerful way to jointly constrain cosmology and galaxy bias. Realising this potential requires accurate modelling of systematic effects such as shape noise, mass-mapping reconstruction, intrinsic alignments and photometric redshift errors, which can otherwise bias the inferred cosmological parameters. We extend the theoretical model of the joint PDF of lensing convergence and galaxy density to include these systematics, together with multiplicative shear bias, and validate it against the CosmoGridV1 simulations at the few-percent level in the bulk of the distribution for a $15\,$arcmin angular smoothing. The joint PDF responds distinctly to each systematic, which breaks degeneracies present in two-point statistics, in particular between $\sigma_8$, linear galaxy bias and multiplicative shear bias. In Fisher and DALI forecasts for a Stage-IV-like survey, marginalising over all systematic parameters, adding the mildly non-linear joint PDF to the tomographic $3\times2$PCF tightens the constraints on $\sigma_8$ and $w_0$ by factors of $2.6$ and $1.9$, and increases the Figure of Merit by factors of $4.5$ for $\{\Omega_{\rm m},\sigma_8,w_0\}$ and $11.4$ for the full set of eight cosmological and systematic parameters. These gains are much larger than with fixed systematics, paving the way toward robust cosmological inference with next-generation data.\par}

\begin{document}

\section{Introduction}

The combination of galaxy clustering and weak gravitational lensing is one of the most powerful probes of the large-scale structure (LSS) of the Universe, providing tight constraints on cosmological parameters by breaking degeneracies between the galaxy--matter connection and the growth of structure. The standard joint analysis, adopted by Stage-III surveys such as DES, KiDS and HSC \citep{DES:2016jjg,Kuijken:2019gsa,Aihara:2017paw}, is the $3\times2$pt analysis \citep{DES:2021wwk,Heymans:2020gsg,Sugiyama:2023fzm,Miyatake:2023njf}, which combines the angular two-point correlations of cosmic shear $\xi_{\pm}$ \citep{DES:2021bvc,DES:2021vln,KiDS:2020suj,Dalal:2023olq}, galaxy clustering  $\xi_{g}$ \citep{DES:2021bat}, and the galaxy--galaxy lensing $\gamma_t(\theta)$ \citep{DES:2021qnp}. The same framework will underpin the analysis of Stage-IV surveys such as \textit{Euclid} \citep{Euclid:2024yrr}, the Vera C. Rubin Observatory LSST \citep{LSST:2008ijt} and the Nancy Grace Roman Space Telescope \citep{Akeson:2019biv}. 

However, gravitational evolution drives the late-time matter distribution away from Gaussianity, so two-point statistics no longer capture the full information content of the field. Higher-order statistics access this non-Gaussian information and can alleviate degeneracies between cosmological parameters, yielding tighter constraints when combined with two-point statistics, particularly in joint analyses of weak lensing and galaxy clustering. Efforts in this direction include mixed aperture statistics of galaxy counts and lensing mass \citep{Schneider:1997qq, Schneider:2005cs}, galaxy-galaxy-galaxy lensing \citep{Simon:2013ps, Linke:2020ssu}, the full set of three-point correlation functions of galaxy positions and shear (the $4\times3$pt) \citep{Bera:2026ykq}, the integrated shear and galaxy three-point correlation functions \citep{Halder:2023kfy}, density split statistics \citep{Gruen_2018,  DES:2017hhj} and map-level analyses with deep learning analysis of combined probes of weak gravitational lensing and galaxy clustering \citep{Kacprzak:2022oit}.

A particularly promising extension of these approaches, most directly of density split statistics, is offered by joint one-point probability distribution functions (PDFs), whose shape in the mildly non-linear regime can be predicted reliably using large deviation theory \citep{Bernardeau:2013dua, Bernardeau:2015khs, Uhlemann:2015npz, Ivanov2019}. Such theoretical models have been developed for the PDF of the weak lensing convergence \citep{Barthelemy:2019ciu, Barthelemy:2020igw, Barthelemy:2023mer, Boyle:2020bqn, Castiblanco:2024xnd, Sreekanth2024},  aperture mass \citep{Barthelemy:2020yva}  and of galaxy counts \citep{Uhlemann:2017kvh, Leicht2019, Friedrich:2019byw, Gould:2024sve}. Combining the two, the joint PDF of galaxy counts and lensing convergence in matched apertures exploits the complementary strengths of both probes and captures their non-Gaussian cross-correlation. In previous work \citep{Friedrich:2025nao}, we presented forecasts for this joint PDF including a quadratic galaxy bias model and quadratic shot noise, thereby addressing the main systematic effects associated with the lens galaxy sample.

A key challenge for any cosmological analysis is the mitigation of systematic effects. If not properly modelled, systematics can bias the inferred cosmological parameters \citep{Joachimi:2015mma, Leonard:2024nnw, Paopiamsap:2023prx}, while marginalising over them can significantly degrade the constraining power. It is therefore essential both to incorporate systematics into the theoretical predictions and to quantify their impact on each statistic. In this work, we extend our previous analysis of the joint PDF of galaxy counts and lensing convergence to the remaining dominant systematics of the source sample such as the effects of mass mapping via Kaiser-Squires reconstruction \citep{Kaiser:1992ps},  multiplicative shear bias \citep{Cragg:2022dkb}, as well as to redshift uncertainties in the lens and source samples \citep{Mill:2025jlc, Euclid:2026rhl, Zhang:2025rxp} and intrinsic alignments (IA) \citep{Lamman:2023hsj,LSSTDarkEnergyScience:2025eza}.

In this paper, we incorporate these effects into the theoretical prediction of the joint PDF and validate the model against the CosmoGridV1 simulation suite~\citep{Kacprzak:2022pww}. We then quantify their impact on cosmological constraints for a Stage-IV-like survey setup. We first perform a Fisher forecast, which assumes a linear response of the data vector to the parameters and therefore a Gaussian posterior, and then go beyond this approximation using the Derivative Approximation for LIkelihoods (DALI) \citep{Sellentin:2014zta}, which captures non-Gaussian features of the posterior. This allows us to quantify the constraining power retained after marginalising over the systematics, to identify the degeneracies between systematic and cosmological parameters, to assess the impact of non-Gaussian features of the posterior, and to compare the robustness of the joint PDF with, and its complementarity to two-point statistics.

\begin{figure}
	\centering
	\includegraphics[width=0.8\columnwidth]{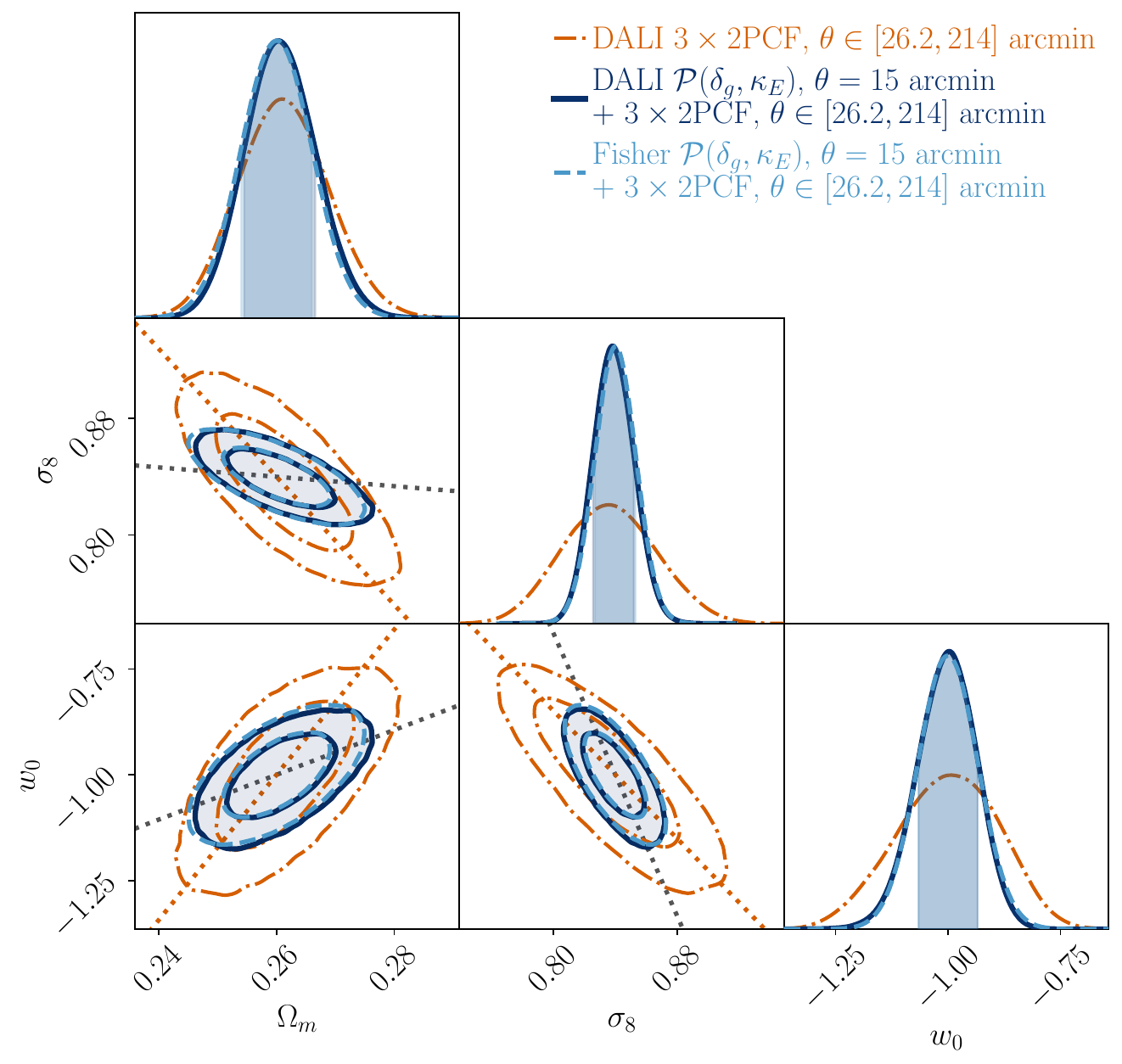}
	\caption{Constraints on the cosmological parameters $\{\Omega_{\rm m},\sigma_8,w_0\}$ from the tomographic $3\times2{\rm PCF}$ analysis with $\theta\in[26.2,214]\,$arcmin (DALI, orange dash-dotted) and from its combination with the joint PDF of galaxy counts and lensing convergence, $\mathcal{P}(\delta_g,\kappa_E)$, for a smoothing scale of $\theta=15\,$arcmin (DALI, dark blue solid and shaded, and Fisher, light blue dashed). The $3\times2{\rm PCF}$ analysis uses four lens and five source redshift bins, while the joint PDF is for a single combination, namely lens bin 2 and the non-tomographic source sample. All other parameters, including galaxy bias, intrinsic alignments, lens and source redshift shifts, and multiplicative shear bias, are marginalised over. The inner and outer contours correspond to the $1\sigma$ and $2\sigma$ levels. The dotted lines show the marginalised degeneracy directions of the joint PDF alone (grey) and of the $3\times2{\rm PCF}$ alone (orange), obtained from the corresponding Fisher matrices. See Section~\ref{sec:Fisher_Analysis} and Fig.~\ref{fig:Fisher_cosmo} for details.}
	\label{fig:main_result}
\end{figure}

Our main result is summarised in Figure~\ref{fig:main_result}. Combining the joint PDF with the tomographic $3\times2{\rm PCF}$ tightens the constraints on $\sigma_8$ and $w_0$ by factors of $2.6$ and $1.9$, respectively, relative to the $3\times2{\rm PCF}$ alone. The Figure of Merit for the cosmological parameters $\{\Omega_{\rm m},\sigma_8,w_0\}$ improves by a factor of $4.5$. These gains hold after marginalising over galaxy bias, intrinsic alignments, redshift uncertainties in both the lens and source samples, and multiplicative shear bias. The improvement arises primarily because the joint PDF breaks the degeneracies between $\sigma_8$, the galaxy bias and the multiplicative shear bias, which limit the two-point analysis, and because its degeneracy directions differ from those of the $3\times2{\rm PCF}$.

The paper is structured as follows. In Section~\ref{sec:Theory_Joint_PDF}, we review the theoretical model for the joint PDF. In Section~\ref{sec:simulations}, we introduce the \textsc{CosmoGridV1} simulations and the setup used for our analysis and validation. In Section~\ref{sec:Modelling_Observational_Systematics}, we describe how systematic effects are incorporated into the joint PDF model and investigate its sensitivity to them. In Section~\ref{sec:derivatives}, we show additional key derivatives. We present the results of our Fisher and DALI forecasts in Section~\ref{sec:Forecasts} and conclude in Section~\ref{sec:conclusions}.

\section{Joint PDF of projected fields}
\label{sec:Theory_Joint_PDF}

In this section, we briefly summarize the theoretical framework used to model the joint probability density function (PDF) of the galaxy density contrast and weak-lensing convergence within apertures of angular radius $\theta$, $\mathcal P_\theta(\delta_g,\kappa)$ following \cite{Friedrich:2025nao}. 

Assuming a spatially flat Universe, the projected galaxy density contrast, $\delta_g$, and convergence field, $\kappa$, can be expressed as weighted line-of-sight projections of the three-dimensional matter density contrast, $\delta_{\rm 3D}$,
\begin{equation}
	\delta_i(\hat{\bm n}) =
	\int_0^\infty d\chi \,
	w_i(\chi)\,
	\delta_{\rm 3D}(\chi\hat{\bm n},\chi),
\end{equation}
with weights $w_i$ for $i={g,\kappa}$, $\delta_{\kappa}=\kappa$, $\chi$ denotes the comoving distance and $w_i(\chi)$ denotes the corresponding projection kernel. The weighting function for the galaxy density is 
\begin{equation}
	w_g(\chi)=n_g(z)\frac{dz}{d\chi},
\end{equation}
where $n_g(z)$ is the redshift distribution of the foreground (lens) galaxies. The weighting function for the convergence (source) field is given by the weak-lensing kernel
\begin{equation}
	\label{eq:weak_lensing_kernel}
	w_\kappa(\chi)= \frac{3\Omega_m H_0^2}{2c^2}
	\int_z^\infty dz'\, \frac{\left[\chi(z')-\chi(z)\right]\chi(z)}
	{\chi(z')} (1+z)n_s(z'),
\end{equation}
where $\Omega_m$ is the present-day matter density parameter, $H_0$ is the Hubble constant, $c$ is the speed of light, and $n_s(z)$ is the source galaxy redshift distribution.

To predict the joint PDF of the projected fields smoothed with a top-hat filter of angular radius $\theta$, we consider the statistics of the three-dimensional matter density averaged within cylindrical cells. At a comoving distance $\chi$, the angular aperture corresponds to a transverse radius $R_\theta=\chi\theta$, while the line-of-sight extent of the cylinder is denoted by $L$. The smoothed density field is then obtained by averaging the three-dimensional matter density contrast over these cylindrical cells using top-hat kernels
\begin{equation}
	\delta_{\theta,\rm cyl}(\bm{x})
	=
	\int d^3\bm{x}'
	W_{2D}(|\bm{\theta}'-\bm{\theta}|,R_\theta)
	W_{1D}\left(|\chi'-\chi|,\frac{L}{2}\right)
	\delta(\bm{x}')\,,
\end{equation}
where $\bm{x}=\chi(\theta\hat{\bm n},1)$. Assuming statistical isotropy, the PDF depends only on the smoothing scale $\theta$ and not on the line-of-sight direction $\hat{\bm n}$. As a first step, we neglect galaxy bias and stochasticity and consider the projected matter density contrast, $\delta_m$, instead of the galaxy density contrast, $\delta_g$. 

The statistics of the smoothed density fields can be characterized through its cumulants, which are conveniently encoded in the cumulant generating function (CGF). Within the large-deviation framework (LDT), the CGF is the natural quantity to model because it can be constructed from the statistics of the matter density in cylindrical cells and subsequently projected along the line of sight. Once the projected CGF is known, the full joint PDF can be recovered through an inverse Laplace transform.

Following \cite{Bernardeau:2000et,Barthelemy:2019ciu}, the projected cumulant generating function (CGF) is computed within the large-deviation framework and written in terms of the CGF of the three-dimensional matter density contrast in cylindrical cells of radius $R_\theta$ and length $L$ as
\begin{equation}
	\phi_\theta(\lambda_m,\lambda_\kappa)
	=
	\int_0^\infty d\chi
	\lim_{L\rightarrow\infty}
	\frac{1}{L}\phi_{\theta,\rm cyl}\Big(
	Lw_g(\chi)\lambda_m +Lw_\kappa(\chi)\lambda_\kappa
	\Big).
\end{equation} 
In this framework, the three-dimensional CGF is obtained via a cylindrical-collapse mapping between the initial linear and late-time density fields. The collapse parameter $\nu$ relating nonlinear and linear densities as $1+\delta_{\rm NL}=(1-\delta_L/\nu)^{-\nu}$ is calibrated to reproduce the skewness predicted by standard perturbation theory, and the resulting CGF is extended to mildly non-linear scales by rescaling with the Halofit non-linear variance \citep{Takahashi:2012em} 
\begin{equation}
	\label{eq:Variance_rescaling}
	\phi_{\text{cyl}}(\lambda) = \frac{\sigma_{\rm cyl,L}^2}{\sigma_{\text{cyl},\rm{NL}}^2}\phi^{\text{l.o}}_{\text{cyl}}\left(\frac{\sigma_{\text{cyl},\rm{NL}}^2}{\sigma_{\rm cyl,L}^2}\lambda\right)\,,
\end{equation}
with 
\begin{equation}
	\label{eq:lambda_values}
	\lambda = Lw_g(\chi)\lambda_m +Lw_\kappa(\chi)\lambda_\kappa\,. 
\end{equation}

The joint PDF of the smoothed matter density contrast and convergence is obtained from the inverse Laplace transform of the projected cumulant generating function (CGF), $\phi_\theta$, according to 
\begin{equation}
	\mathcal{P}_\theta(\delta_m,\delta_{\kappa})
	=
	\int
	\frac{d\lambda_m d\lambda_\kappa}{(2\pi)^2}
	\exp\left[
	\phi_\theta(i\lambda_m,i\lambda_\kappa)
	- i\lambda_m\delta_m
	- i\lambda_\kappa \delta_{\kappa}
	\right].
\end{equation}

The relation between the matter and galaxy density contrast is encoded in the conditional joint PDF of galaxy density contrast given the matter density contrast in an aperture of size $\theta$,  $\mathcal{P}_{\theta}(\delta_g|\delta_m)$. When combined with the  matter density contrast and the convergence joint PDF and integrating over the matter density contrast we obtain our desired joint PDF  
\begin{equation}
	\mathcal{P}_\theta(\delta_g,\kappa) = \int d\delta_m \mathcal{P}_\theta(\delta_g|\delta_m)\mathcal{P}_\theta(\delta_m,\kappa)\,.
\end{equation}
The joint conditional PDF $\mathcal{P}_\theta(\delta_g|\delta_m)$ is parametrised by the conditional mean $\langle N_g|\delta_m \rangle = \bar{N}_g(1+\langle\delta_g|\delta_m\rangle)$ and the conditional variance to mean ratio $\langle N_g^2|\delta_m \rangle/\langle N_g|\delta_m \rangle$ of galaxy number counts $N_g$ at a given matter density contrast. We model the conditional mean using the quadratic Eulerian bias model as
\begin{equation}
	\langle \delta_g|\delta_m \rangle = b_1^{E}\delta_m + \frac{b_2^E}{2}\left(\delta_m^2-\sigma_m^2\right)\,,
\end{equation}
and the conditional variance using the shot noise model proposed in \cite{DES:2017hhj,Friedrich:2021xff} which is given as a quadratic polynomial expansion in $\delta_m$ as  
\begin{equation}
	\frac{\langle N_g^2|\delta_m \rangle}{\langle N_g|\delta_m \rangle} = \alpha_0 +\alpha_1\delta_m+\alpha_2\delta_m^2\,.
\end{equation}

\section{Simulations}
\label{sec:simulations}

To validate the joint PDF theory predictions and estimate the covariance for our subsequent analysis, we use the CosmoGridV1 simulation suite~\citep{Kacprzak:2022pww}. CosmoGridV1 consists of dark-matter-only $N$-body simulations run with the \textsc{PkdGrav3} code, each following $832^3$ particles in a periodic box of side $L_{\rm box} = 900\,h^{-1}{\rm Mpc}$, evolved with 140 base time steps from $z = 99$ to $z = 0$. For the fiducial cosmology, this corresponds to a particle mass of $9.08 \times 10^{10}\,h^{-1}M_\odot$. The past lightcone is constructed using box replication and stored as 69 spherical shells of particle counts on \textsc{HEALPix} maps with $N_{\rm side} = 2048$, covering the redshift range $0 < z < 3.5$. The shell thickness increases with redshift, being approximately 40, 55 and $90\,h^{-1}{\rm Mpc}$ at $z = 0$, 0.5 and 1.5, respectively. To avoid lines of sight crossing the same structures in consecutive box replicas, the lightcone is built with a shell permutation scheme, in which groups of shells are taken from simulations with independent initial conditions and are randomly flipped and rotated before projection. We use the fiducial cosmology, which has 200 independent simulations; the values of the cosmological parameters are given in Table~\ref{tab:cosmology_table}.
\begin{table}
	\begin{centering}
		\setlength{\tabcolsep}{4pt}
		\begin{tabular}{cccccccc}
			\toprule 
			& $\Omega_{m}$ & $\Omega_{b}$ & $\sigma_{8}$ & ${\rm h}$ & $n_{s}$ & $w_{0}$ & $\sum m_\nu\,[{\rm eV}]$\tabularnewline
			\midrule 
			CosmoGridV1 & $0.26$ & $0.0493$ & $0.84$ & $0.673$ & $0.9649$ & $-1.0$ & $0.06$\tabularnewline
			\bottomrule
		\end{tabular}
		\par\end{centering}
	\caption{Cosmological parameters of the fiducial CosmoGridV1 simulation suite.}
	\label{tab:cosmology_table}
\end{table}

\subsection{Stage~IV-like redshift distributions}

Using the Stage~IV-like redshift distributions, we construct two sets of maps: weak-lensing convergence maps for the background galaxies, hereafter the ``source'' sample, and galaxy density contrast maps for the foreground galaxies, hereafter the ``lens'' sample. For both samples, the overall redshift distribution is modelled with the parametrization \citep{Smail:1994sx,LSSTDarkEnergyScience:2018jkl,Euclid:2019clj}
\begin{equation}
	n(z) = z^{\alpha} \exp\left[-\left(\frac{z}{z_0}\right)^{\beta}\right]\,,
\end{equation}
with $\alpha = 2.0$, $\beta=1.5$, $z_0=0.63$.

The source sample has a total number density of $\bar{n}_{\rm s} = 30\,\mathrm{gal\,arcmin^{-2}}$ and is divided into five equi-populated
tomographic bins. The lens sample has a total number density of $\bar{n}_{\rm g} = 10\,\mathrm{gal\,arcmin^{-2}}$ and is divided into four equi-populated tomographic bins, each of which is convolved with a Gaussian photometric redshift error of standard deviation $\sigma_z(1+z)$, with $\sigma_z = 0.05$. The resulting tomographic distributions are shown in Figure~\ref{fig:nz}.

\subsection{Foreground (lens) galaxy clustering maps}

\begin{figure}
	\centering
	\includegraphics[width=0.7\textwidth]{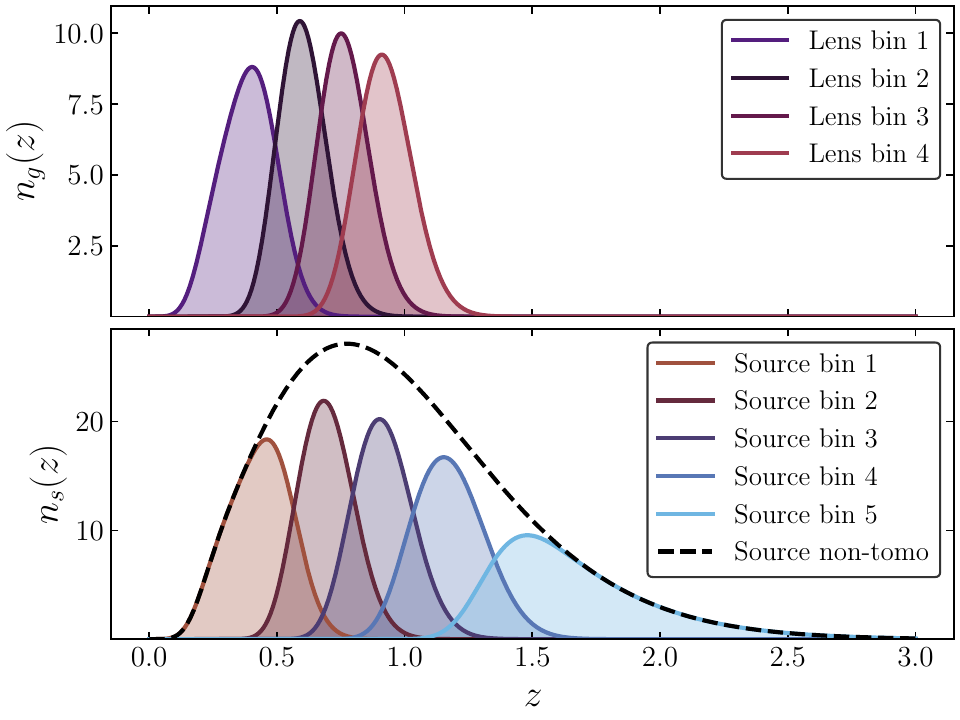}
	\caption{Redshift distributions. Top: foreground galaxy clustering sample (lenses). Bottom: weak-lensing source sample (sources).}\label{fig:nz}
\end{figure}

We create the lens galaxy samples in three steps. First, for each lens tomographic bin $i$, shown in the upper panel of Figure~\ref{fig:nz}, we take the projected matter density contrast $\delta_{{\rm m},i}(\hat{\bm{n}})$, obtained by summing the CosmoGridV1 density shells weighted by the redshift distribution of that bin, $n_{{\rm g},i}(z)$. Second, we convert the matter density contrast into a galaxy density contrast $\delta_{{\rm g},i}$ using a linear bias model, with bias parameters $b_{1,i}$ increasing with redshift as listed in Table~\ref{tab:bias}. Third, we turn this continuous field into a discrete galaxy catalogue by drawing the number of galaxies of bin $i$ in each \textsc{HEALPix} pixel $p$ from a Poisson distribution,
\begin{equation}
	N_{p,i} \sim \mathcal{P}\big(\lambda_{p,i}\big)\,, \qquad
	\lambda_{p,i} = \bar{n}_{{\rm g},i}\,A_{\rm pix}\,\big[1 + \delta_{{\rm g},i}(p)\big]\,,
\end{equation}
where $\bar{n}_{{\rm g},i}$ is the mean number density of lens bin $i$ and $A_{\rm pix}$ is the pixel area. The Poisson sampling introduces the shot noise expected from a finite number of galaxies.
\begin{table}
	\begin{centering}
		\setlength{\tabcolsep}{4pt}
		\begin{tabular}{ccccc}
			\toprule 
			Lens bin & 1 & 2 & 3 & 4\tabularnewline
			\midrule 
			$\bar{n}_{g}$ $[{\rm gal\,arcmin^{-2}}]$ & $7.38$ & $7.38$ & $7.38$ & $7.38$\tabularnewline
			\midrule 
			$b_{1}$ & $1.3$ & $1.5$ & $1.7$ & $1.9$\tabularnewline
			\bottomrule
		\end{tabular}
		\par\end{centering}
	\caption{Mean lens number density $\bar{n}_g$, in galaxies per arcmin$^{2}$, and linear galaxy bias $b_1$ for each tomographic bin of the lens sample.}
	\label{tab:bias}
\end{table}

To mimic a partial-sky survey, we divide each full-sky map into eight octants and treat each octant as an independent patch. Within each octant, we compute the observed galaxy density contrast relative to the mean number of galaxies per pixel in that octant, $\bar{N}_i$,
\begin{equation}
	\delta_{{\rm g},i}^{\rm obs}(p) = \frac{N_{p,i}}{\bar{N}_i} - 1\,,
\end{equation}
so that the mean density is estimated from the data, as in a real survey. Finally, we smooth the map with a top-hat filter of radius $\theta$ and remove pixels whose filter extends beyond the octant boundary.

{}

\subsection{Weak-lensing source maps}
\label{sec:source_maps}

We create the weak lensing maps in four steps. First, for each source tomographic bin $i$, we compute the convergence $\kappa_i(\hat{\bm{n}})$ in the Born approximation by summing the CosmoGridV1 density shells along the line of sight, weighted by the lensing kernel (Equation~\ref{eq:weak_lensing_kernel}) of that bin. Second, since weak lensing surveys measure galaxy shapes rather than the convergence directly, we convert each full-sky convergence map into a shear map $\bm{\gamma} = (\gamma_1, \gamma_2)$ using the spherical Kaiser-Squires relation in harmonic space~\citep{Kaiser:1992ps}. Third, we add shape noise to account for the random intrinsic ellipticities of galaxies. In each pixel, we add to each shear component an independent Gaussian random number with zero mean and standard deviation
\begin{equation}
	\sigma_{\rm pix} = \frac{\sigma_\epsilon}{\sqrt{\bar{n}_{{\rm s},i}\, A_{\rm pix}}}\,,
\end{equation}
where $\sigma_\epsilon = 0.26$ is the intrinsic ellipticity dispersion per component, $\bar{n}_{{\rm s},i}$ is the number density of source bin $i$ and $A_{\rm pix}$ is the pixel area. Fourth, we reconstruct the convergence from the noisy shear, as would be done with real data. Using the same eight octants as for the lens sample, we set the shear to zero outside the octant and apply the inverse spherical Kaiser-Squires transform. We keep the E-mode convergence, which contains the cosmological signal, and discard the B-mode. Because the shear is only known within the octant, the reconstruction mixes modes near the boundary. Together with the shape noise, this is one of the mass mapping effects that we model in Section~\ref{sec:Modelling_Observational_Systematics}.

Finally, as for the lens sample, we smooth the reconstructed convergence with a top-hat filter of radius $\theta$, remove pixels whose filter extends beyond the octant boundary, and subtract the mean of the remaining pixels.

\subsubsection*{Intrinsic Alignment infusion on convergence maps}
\label{sec:IA_simulations}

We include intrinsic alignments (IA) using the non-linear alignment (NLA) model \citep{Hirata:2004gc, Bridle:2007ft}. This model assumes that galaxy shapes preferentially align with the surrounding tidal field, such that the intrinsic ellipticity components are
\begin{align}
	\label{eq:IA_ellipticity}
	\epsilon_{{\rm IA},1} & = A(z)\left(s_{11}-s_{22}\right)\,, \\
	\epsilon_{{\rm IA},2} & = 2A(z)\,s_{12}\,,
\end{align}
where $s_{ij} = \partial_i\partial_j \Phi(\bm{x})$ are the Cartesian components of the tidal tensor, defined as second derivatives of the gravitational potential $\Phi(\bm{x})$. The redshift-dependent amplitude is
\begin{equation}
	\label{eq:NLA_infusion}
	A(z) = -A_{\rm IA} \left(\frac{1+z}{1+z_{\rm piv}}\right)^{\eta_{\rm IA}} \frac{C_1\, \rho_{\rm crit}\, \Omega_{\rm m}}{D(z)}\,,
\end{equation}
where $A_{\rm IA}$ controls the strength of the IA signal, $\eta_{\rm IA}$ its redshift dependence, $z_{\rm piv} = 0.62$ is the pivot redshift, $\rho_{\rm crit}$ is the critical density today, $D(z)$ is the linear growth factor normalised to unity today, and $C_1 = 5\times 10^{-14}\,h^{-2}M_\odot^{-1}{\rm Mpc}^3$ is a normalisation constant \citep{Brown:2000gt}. 

Since the intrinsic ellipticity in Eq.~\eqref{eq:IA_ellipticity} has the same form as a shear field generated by the gravitational potential $\Phi$, its corresponding E-mode convergence, $\kappa_{\rm IA}$, is proportional to the matter density contrast. The IA contribution can therefore be computed directly from density shells. We use the IA shells provided with CosmoGridV1 \citep{Kacprzak:2022pww}, computed following \cite{Fluri:2019qtp} and \cite{Zurcher:2022clh}, and project them with the redshift distribution of each source tomographic bin $i$,
\begin{equation}
	\kappa_{{\rm IA},i}(\hat{\bm{n}}) = \sum_{b} W^{\rm IA}_{i,b}\, \delta^{\rm IA}_b(\hat{\bm{n}})\,, \qquad
	W^{\rm IA}_{i,b} = \frac{\int_{\Delta z_b} {\rm d}z\, A(z)\, n_i(z)}{\int_0^{\infty} {\rm d}z\, n_i(z)}\,,
\end{equation}
where $\delta^{\rm IA}_b$ is the IA shell $b$ with redshift range $\Delta z_b$. Unlike the lensing kernel, the NLA kernel weights the shells by the source redshift distribution itself, since the alignment is set by the tidal field at the position of the galaxies. We add the resulting map to the lensing convergence, $\kappa_i = \kappa_{{\rm lens},i} + \kappa_{{\rm IA},i}$, before the conversion to shear, the addition of shape noise and the Kaiser--Squires reconstruction (Section~\ref{sec:source_maps}), so that the IA signal goes through the same mass mapping and noise pipeline as the lensing signal. We use fiducial values $A_{\rm IA} = 1.0$ and $\eta_{\rm IA} = 0.0$.

\section{Modelling Astrophysical and Observational Systematics}
\label{sec:Modelling_Observational_Systematics}
Observed galaxy shapes are affected by both weak gravitational lensing and the intrinsic ellipticities of galaxies. The convergence field is not directly observable and must be reconstructed from these noisy shear measurements, which introduces further observational effects that modify the measured signal. In addition, uncertainties in the photometric redshift distributions of the lens and source galaxies propagate into the predicted signal. Beyond these observational effects, astrophysical processes such as intrinsic alignments and baryonic feedback also alter the signal. Both observational and astrophysical systematics must be accurately modelled to avoid biases in cosmological inference.

In this section, we first incorporate convergence reconstruction and shape noise directly into the theoretical prediction. We then study the response of the joint PDF $\mathcal{P}(\delta_g,\kappa_E)$ to the multiplicative shear bias and to uncertainties in the lens and source redshift distributions, followed by intrinsic alignments and a brief discussion of baryonic feedback.

The sensitivity to each parameter is quantified using finite-difference derivatives,
\begin{equation}
	\label{eq:derivative}
	\frac{\partial \mathcal{P}(\delta_g,\kappa_E)}{\partial p} = \frac{\mathcal{P}(\delta_g,\kappa_E;\,p_{\rm fid}+\Delta p)-\mathcal{P}(\delta_g,\kappa_E;\,p_{\rm fid}-\Delta p)}{2\Delta p}\,,
\end{equation}
where $p_{\rm fid}$ is the fiducial value of the parameter $p$ and $\Delta p$ the step size given in Table~\ref{tab:step_size}.

We also examine the conditional mean of the galaxy density contrast at fixed convergence,
\begin{equation}
	\label{eq:conditional_mean}
	\langle\delta_g|\kappa_E\rangle = \frac{1}{\mathcal{P}(\kappa_E)}\int {\rm d}\delta_g\,\delta_g\,\mathcal{P}(\delta_g,\kappa_E)\,,
\end{equation}
whose slope is set, to leading order, by the ratio of the lens-source cross-covariance, $\sigma_{g\kappa}\equiv\langle\delta_g\kappa_E\rangle$, to the convergence variance. We also use the lens-source correlation coefficient $\rho$, which measures the strength of the correlation between the two fields independently of their amplitudes,
\begin{equation}
	\label{eq:cond_mean_slope}
	\langle\delta_g|\kappa_E\rangle \approx \frac{\sigma_{g\kappa}}{\sigma^2_{\kappa_E}}\,\kappa_E\,,
	\qquad
	\rho \equiv \frac{\sigma_{g\kappa}}{\sigma_g\,\sigma_{\kappa_E}}\,.
\end{equation}

Together with the two marginals, $\mathcal{P}(\kappa_E)$ and $\mathcal{P}(\delta_g)$, the conditional mean captures most of the information in the joint PDF. The derivatives of these three statistics are shown in Fig.~\ref{fig:marginal_derv} and discussed in Section~\ref{sec:derivatives}, together with the derivative of the joint PDF with respect to $w_0$.

\subsection{Kaiser-Squires reconstruction}
\label{sec:KS_model}

The convergence field $\kappa$ is not directly observable and must be reconstructed from shear measurements using the Kaiser-Squires (KS) inversion \citep{Kaiser:1992ps}. The reconstruction decomposes the signal into electric ($E$) and magnetic ($B$) modes, yielding the convergence fields $\kappa_E$ and $\kappa_B$. In the absence of systematic effects, weak gravitational lensing generates only $E$-modes, while the $B$-mode signal is expected to vanish. However, survey masks and finite field boundaries introduce mode mixing, which leads to leakage of power from $E$- to $B$-modes and modifies the variance of the reconstructed convergence field.

To account for this effect on the weak lensing convergence alone, we follow the approach of \cite{Barthelemy:2023mer, Castiblanco:2024xnd} and forward-model the impact of masking by rescaling the non-linear variance entering Eq.~\eqref{eq:Variance_rescaling} using the pseudo-$C_\ell$ formalism \citep{Hikage:2010sq}. The rescaling is given by the ratio between the variance of the KS-reconstructed field $\langle \delta_{E,\theta}^2\rangle$ and the variance of the true (unreconstructed) matter density field $\langle \delta_\theta^2\rangle$, defined as
\begin{equation}
	\langle \delta_\theta^2\rangle = \sum_{\ell} \frac{2\ell+1}{4\pi \chi(z)^2}\, W_\ell(\theta)^2\, P_{\rm NL}\big(\ell/\chi(z),z\big) ,
\end{equation}
with the angular top-hat window function in harmonic space $W_\ell(\theta)$ given in terms of the Legendre polynomials $P_\ell$
\begin{equation}
	W_\ell(\theta)=\frac{P_{\ell-1}(\cos\theta)-P_{\ell+1}(\cos\theta)}{(2\ell+1)(1-\cos\theta)} ,
\end{equation}
and
\begin{equation}
	\langle \delta_{E,\theta}^2\rangle = \frac{1}{f_{\theta,\,\rm mask}} \sum_{\ell} \frac{2\ell+1}{4\pi \chi(z)^2}\, W_\ell(\theta)^2\, f_{\ell}^{-1} \sum_{\ell'} M_{\ell \ell'}^{EE}\, P_{\rm NL}\big(\ell'/\chi(z),z\big)\, f_{\ell'} .
\end{equation}
The mode-coupling matrix $M^{EE}_{\ell\ell'}$ accounts for how the mask affects the $E$-mode power spectrum, and we compute it with the pseudo-$C_\ell$ code \texttt{NaMaster} \citep{Alonso:2018jzx}. Since the mask acts on the spin-2 shear field rather than on the convergence, the power spectrum is first converted to the shear $E$-mode power spectrum with the factor
\begin{equation}
	f_\ell = \frac{(\ell+2)(\ell-1)}{\ell(\ell+1)} ,
\end{equation}
which relates the shear and convergence power spectra on the sphere, $C^{\gamma}_\ell = f_\ell\, C^{\kappa}_\ell$. After applying the mode coupling, the factor $f_\ell^{-1}$ converts the result back to the convergence. Finally, since the pseudo-$C_\ell$ formalism yields the variance averaged over the full sky, $f_{\theta,\,\rm mask}$ converts it to the variance inside the survey footprint. It is a geometrical factor that depends on the smoothing scale $\theta$, defined as
\begin{equation}
	\label{eq:f_mask}
	f_{\theta,\,\rm mask} = \frac{\sigma^2_{\theta,\,\rm unmasked}}{\sigma^2_{\theta,\,\rm masked}} ,
\end{equation}
where both variances are computed from the same smoothed KS-reconstructed map, $\sigma^2_{\theta,\,\rm unmasked}$ over all pixels of the sphere and $\sigma^2_{\theta,\,\rm masked}$ only over the pixels inside the survey footprint.

When we consider only the convergence PDF, we forward model this effect to the variance and higher-order cumulants by rescaling the non-linear variance $\sigma_{\text{cyl},\rm{NL}}^2$ entering Eq.~\eqref{eq:Variance_rescaling} by the ratio between the variance of the KS-reconstructed field $\langle \delta_{E,\theta}^2\rangle$ and that of the true field $\langle \delta_\theta^2\rangle$. Within the model, this  assumes that the reconstruction affects the higher-order cumulants only through the variance in a way that leaves the reduced cumulants unchanged. 

In the case of the joint PDF, however, this approach cannot be applied directly, since this rescaling would also affect the variance and higher-order cumulants of the lens sample, which is not subject to the KS reconstruction. To avoid this, we instead introduce a linear bias for the weak-lensing sample, given by
\begin{equation}
	\label{eq:a_mix}
	a_{ \rm mix} = \frac{\sqrt{\langle \delta_{E\theta}^2\rangle}}{\sqrt{\langle \delta_\theta^2\rangle}}\,.
\end{equation}

This bias absorbs the rescaling and effectively modifies the non-linear variance in each redshift slice of the weak-lensing sample, and we assume that the cumulants of the rescaled field $\delta_{E,\theta}/\sigma_{E,\theta}$ agree with those of $\delta_{\theta}/\sigma_{\theta}$, where $\delta_\theta$ and $\delta_{E,\theta}$ denote the true and reconstructed density in cylinders and $\sigma_\theta$ and $\sigma_{E,\theta}$ their standard deviations. This approach corrects the variance but does not preserve the hierarchical structure of the cumulants of the matter density in cylinders, on which the convergence PDF model is built. In each redshift slice, the reduced cumulants of the reconstructed density are rescaled as
\begin{equation}
	\label{eq:Sn_rescaling}
	S^{\delta_E}_{n} \equiv \frac{\langle\delta_{E,\theta}^n\rangle_c}{\langle\delta_{E,\theta}^2\rangle_c^{\,n-1}} = a_{\rm mix}^{2-n}\, S^{\delta}_{n}\,,
\end{equation}
where $S^{\delta}_{n}$ are the reduced cumulants of the true density in cylinders, $\delta_\theta$. Since the convergence is a weighted projection of these slices, this rescaling propagates to the reduced cumulants of the reconstructed convergence, $S^{\kappa_E}_n$, relative to those of the true convergence, $S^{\kappa}_n$.

\begin{figure}
	\centering
	\includegraphics[width=0.7\textwidth]{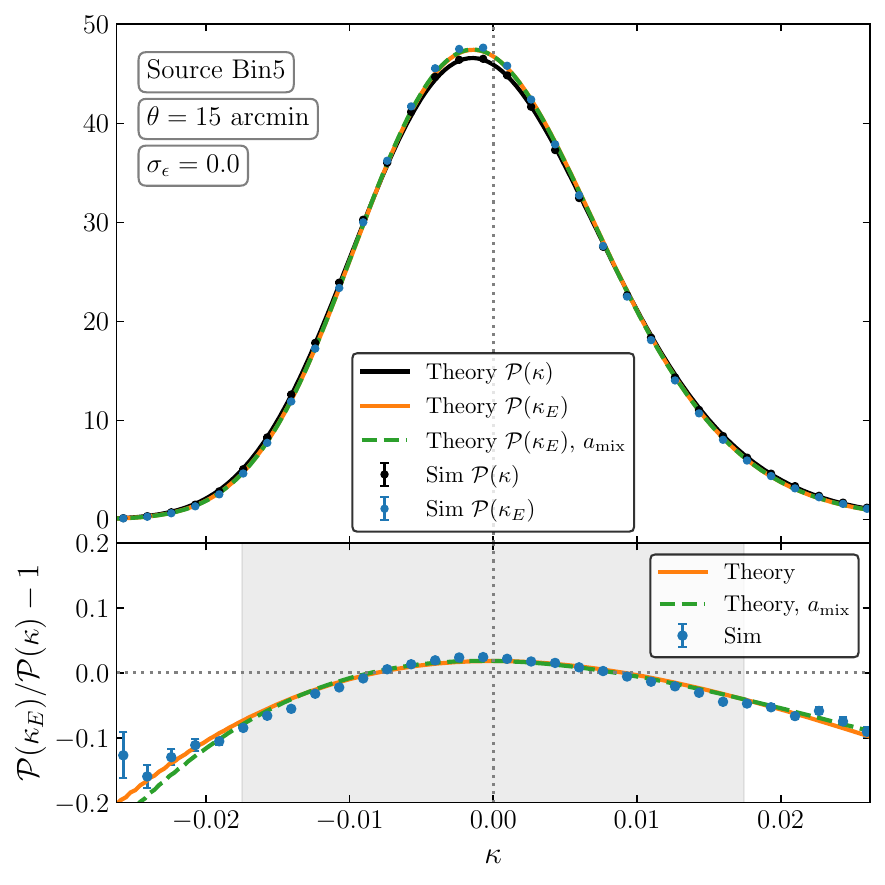}
	\caption{Effect of the KS reconstruction on the noiseless convergence PDF for source bin 5 and a smoothing scale of $\theta = 15$~arcmin. \textit{Upper panel}: PDF of the true convergence, $\mathcal{P}(\kappa)$, from simulations (black points) and theory (black line), and of the KS-reconstructed convergence, $\mathcal{P}(\kappa_E)$, from simulations (blue points) and from two theoretical predictions. The solid orange line is obtained by rescaling the non-linear variance in the cumulant generating function (CGF; see Eq.~\eqref{eq:Variance_rescaling}) by the ratio of the variances, which leaves the reduced cumulants unchanged. The dashed green line is our method based on the linear bias $a_{\rm mix}$, used for the joint PDF. \textit{Lower panel}: ratio $\mathcal{P}(\kappa_E)/\mathcal{P}(\kappa)-1$ for the simulations (blue points) and the two theoretical approaches (same line styles as above). The grey shaded region marks the $\pm 2\sigma$ interval of the true convergence.}
	\label{fig:KS_test}
\end{figure}

We validate both theoretical methods against noiseless simulations in which the KS reconstruction is applied to masked shear maps. In the first method, the non-linear variance entering the cylindrical cumulant generating function is rescaled (see Eq.~\ref{eq:Variance_rescaling}), leaving the reduced cumulants unchanged. In the second, used for the joint PDF, the weak-lensing sample is rescaled by the linear bias $a_{\rm mix}$. Figure~\ref{fig:KS_test} shows that the reconstruction makes the PDF narrower, and that both methods reproduce the simulated PDF ratio at the per cent level within $\pm 2\sigma$, with their variance accurate to better than $0.5\%$.

To understand the tails, we compare the two methods with measurements on the convergence maps of the simulations, using the cumulants of the standardised convergence, $\kappa/\sigma_\kappa$, where $\sigma_\kappa$ is the standard deviation of the smoothed convergence field, 
\begin{equation}
	c_n^\kappa\equiv \left\langle\left(\frac{\kappa}{\sigma_\kappa}\right)^{\!n}\right\rangle_c 
	\,,\quad 
	S^{\kappa}_n=c_n^\kappa \sigma_\kappa^{n-2}
\end{equation}
for the true field, and analogously for the KS-reconstructed field, where $S^{\kappa}_n$ are the reduced cumulants of the convergence. The standardised cumulants are invariant under a linear rescaling of the field. Rescaling the non-linear variance at fixed reduced cumulants instead predicts a ratio of $(\sigma_{\kappa_E}/\sigma_\kappa)^{n-2}$, which is below unity, since the reconstruction reduces the variance. We measure these ratios for $n=3$ and $4$, for maps smoothed at $\theta = 10$, $15$ and $20$~arcmin, for source bin 5 and the non-tomographic case. At third order, the ratio is within about $1\%$ of unity in all cases, as predicted by the linear bias. At fourth order, it exceeds unity and grows with the smoothing scale, from $1.04$ to $1.10$ for source bin 5 and from $1.03$ to $1.05$ for the non-tomographic case, which neither method reproduces. A model of the reconstruction that also captures the fourth-order cumulant requires further investigation, since existing treatments such as \cite{DES:2019ujq} extend only to third order and assume that the reduced skewness is unaffected by the mask, and we leave this for future work. For the purposes of this analysis, these effects are confined to the tails, and both methods remain accurate within the $\pm 2\sigma$ region that we use.

{}

\subsection{Shape noise}

The intrinsic ellipticity of galaxies is the dominant source of statistical noise in cosmic shear, known as shape noise. It is typically modelled as a Gaussian random variable with variance $\sigma^2_{\epsilon}$ per ellipticity component. Assuming that shape noise and the cosmic shear signal are uncorrelated, the PDF of their sum is the convolution of their individual PDFs. The impact of shape noise on the convergence PDF is therefore included by convolving it with a zero-mean Gaussian of variance \citep{DES:2016wzy,Boyle:2020bqn}
\begin{equation}
	\label{eq:shape_noise_variance}
	\sigma^2_{\rm SN} = \frac{\sigma^2_{\epsilon}}{\bar{n}_s\,\Omega_{\theta}}\,,
\end{equation}
where $\Omega_{\theta}$ is the area of the aperture of size $\theta$ and $\bar{n}_s$ is the mean galaxy number density. In a galaxy survey analysis, the shape noise PDF can be inferred directly by randomly rotating galaxy shapes to erase the cosmic shear signal and then convolved with the predicted weak lensing PDF.

The KS reconstruction also affects the shape noise. To include this effect consistently, we construct KS-reconstructed convergence maps containing only shape noise. We generate mock shear catalogues from a random galaxy population with the same number density as the signal mocks and intrinsic ellipticity variance $\sigma^2_{\epsilon}$, and apply the same Kaiser--Squires reconstruction, mask and smoothing as for the signal maps. Since the reconstruction is linear, signal and noise remain additive, and we convolve the reconstructed convergence PDF with a Gaussian whose variance is measured from the shape-noise-only maps. Testing this procedure for different smoothing scales, we find that the reconstructed shape noise remains Gaussian, but with a variance smaller than that given by Eq.~\eqref{eq:shape_noise_variance}.

The effect of the survey mask on the reconstructed shape noise can be understood analytically, up to a single measured geometrical factor. The variance of the reconstructed shape noise inside the survey footprint differs from Eq.~\eqref{eq:shape_noise_variance} because of two effects. First, the Kaiser-Squires reconstruction conserves the total power of the field, and for pure noise this power is split equally between the $E$ and $B$ modes. The $E$-mode noise power integrated over the full sky is therefore reduced by the observed sky fraction $f_{\rm sky}$, and the variance inside the footprint depends on how this power is distributed between the footprint and the masked regions. Second, the top-hat filtering performed in harmonic space truncates at the maximum multipole $\ell_{\rm max}$, which removes part of the high-$\ell$ noise power. Combining both effects, we obtain
\begin{equation}
	\frac{\sigma^2_{E,\,\rm SN}}{\sigma^2_{\rm SN}} \simeq \frac{f_{\rm sky}}{f_{\theta,\,\rm mask}}\left(1 - \frac{2}{\pi\,\theta\,\ell_{\rm max}}\right) ,
\end{equation}
where $f_{\theta,\,\rm mask}$ is the geometrical factor defined in Eq.~\eqref{eq:f_mask}, here measured from the reconstructed shape-noise maps, and the term in parentheses is the fraction of the top-hat variance retained below $\ell_{\rm max}$.

\subsection{Joint PDF validation with KS reconstruction and shape noise}
\begin{figure}
	\centering
	\includegraphics[width=0.49\textwidth]{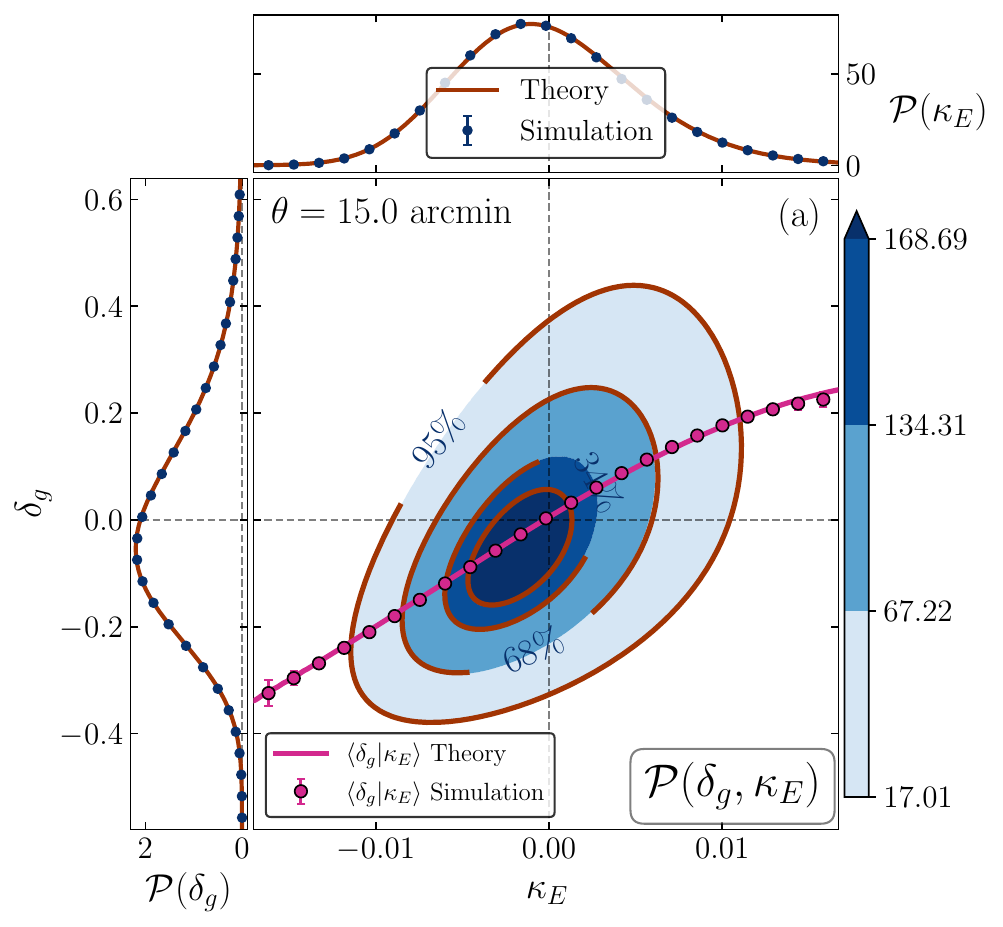}
	\includegraphics[width=0.49\textwidth]{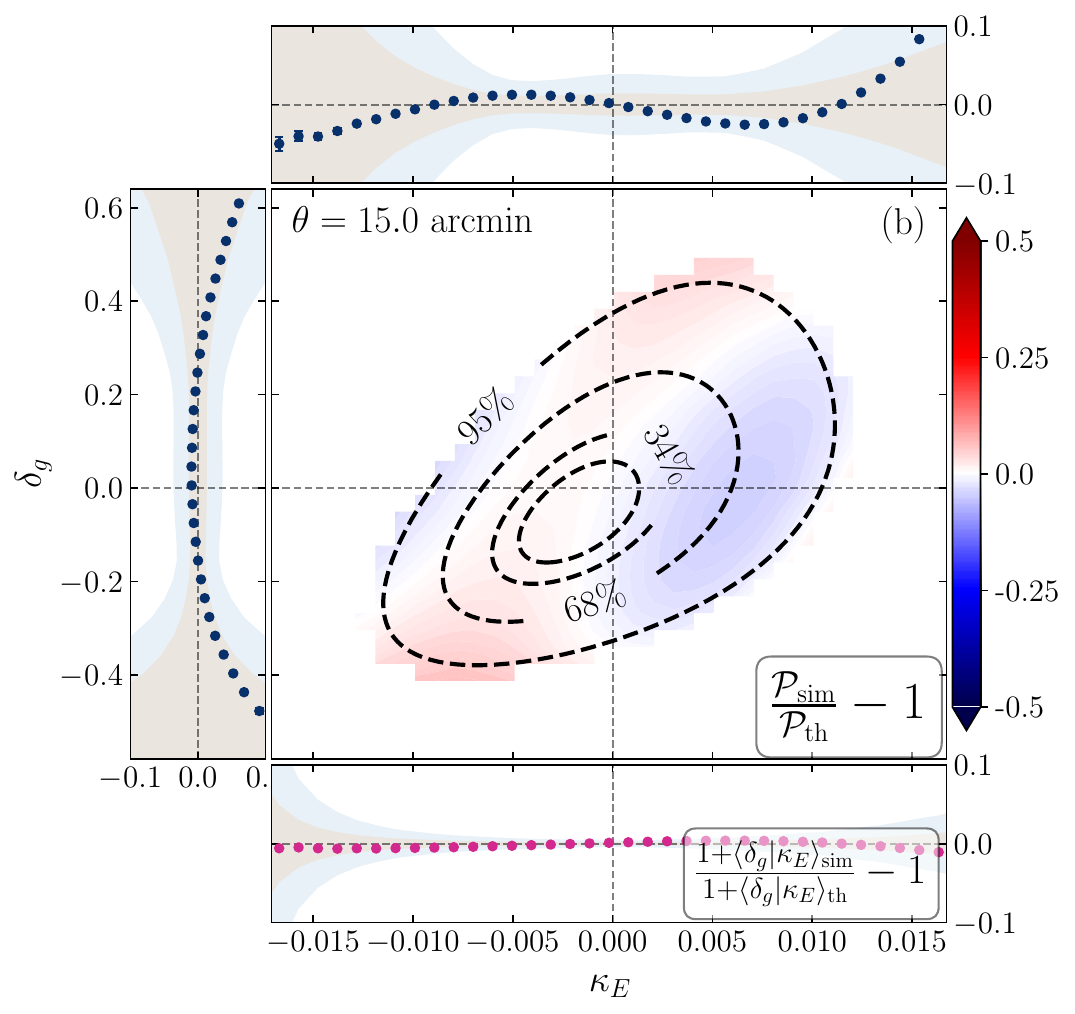}
	\caption{\textbf{Joint PDF $\mathcal{P}(\delta_g,\kappa)$ validation.} Comparison between the theoretical prediction and CosmoGridV1 measurements for the joint PDF $\mathcal{P}(\delta_g,\kappa_E)$ of the photometric galaxy density contrast $\delta_g$ in lens bin 2 and the non-tomographic KS-reconstructed noisy weak-lensing convergence $\kappa_E$. The fields are smoothed with a top-hat aperture of $15\,\mathrm{arcmin}$. (a): Joint PDF, with the theoretical prediction shown by orange contour lines and the simulation measurement represented by the blue colour map. The magenta line and points show the conditional mean $\langle\delta_g|\kappa_E\rangle$ from theory and simulations, respectively. The model assumes linear galaxy bias and Poisson shot noise for the lens sample. (b): Fractional residuals between theory and simulations for the joint PDF, its marginal distributions, $\mathcal{P}(\delta_g)$ and $\mathcal{P}(\kappa)$, and the conditional mean, computed for $1+\langle\delta_g|\kappa_E\rangle$ (bottom panel). The blue and orange bands represent the expected statistical errors for the first and final data releases of a Stage IV survey, respectively.}
	\label{fig:Joint_CosmoGrid}
\end{figure}{}
We now validate our full joint PDF model including the effect of the KS reconstruction and shape noise, using the non-tomographic source sample and tomographic bin 2 of the lens sample. We compare our theoretical predictions with measurements from the CosmoGridV1 simulations, including both shape noise and the effects of the KS reconstruction. In the theoretical prediction, the impact of the KS reconstruction on the convergence field is included through the linear bias $a_{\rm mix}$ described in Section~\ref{sec:KS_model} (Eq.~\eqref{eq:a_mix}), while its effect on shape noise is accounted for by convolving the convergence PDF with a Gaussian whose variance is measured from KS-reconstructed shape-noise-only maps. Figure~\ref{fig:Joint_CosmoGrid}(a) shows the joint PDF of the KS-reconstructed weak-lensing convergence $\kappa_E$ and the photometric galaxy density contrast $\delta_g$, smoothed with a top-hat aperture of $15\,\mathrm{arcmin}$. The theoretical prediction, shown by the orange contour lines, is compared with the simulation measurement, represented by the blue colour map. The model assumes a linear galaxy bias for lens bin 2, with $b_1$ given in Table~\ref{tab:bias} and $b_2=0$, Poisson shot noise ($\alpha_0=\alpha_1=\alpha_2=0$) for the lens sample. Figure~\ref{fig:Joint_CosmoGrid}(b) shows the fractional residuals between theory and simulations for the joint PDF, together with the residuals of the corresponding marginal distributions. We find agreement at the level of approximately $1.3$, $2.6$, $4.5$ and $5.1\%$ within regions enclosing $12$, $34$, $68$ and $95\%$ of the total probability, respectively, while the marginal PDFs $\mathcal{P}(\delta_g)$ and $\mathcal{P}(\kappa_E)$ show fractional errors below $5\%$ across the bulk of the distributions, while the conditional mean, expressed as $1+\langle\delta_g|\kappa_E\rangle$, is recovered to better than $2\%$.

Hereafter, all results, including the derivatives and forecasts, refer to the joint PDF $\mathcal{P}(\delta_g,\kappa_E)$, with the KS reconstruction applied to both the convergence signal and the shape noise.

\subsection{Multiplicative shear bias}

Since the shear signal is recovered from the shapes of galaxies, imperfections in this process can systematically change the amplitude of the recovered shear. These biases can have different sources, such as imperfect galaxy-shape measurements \citep{Huterer:2005ez}, noise bias \citep{Kacprzak:2012kf}, model-fitting bias \citep{Voigt:2009mj}, selection effects \citep{Hirata:2003cv}, blending \citep{DES:2020lsz}, and imperfect PSF correction \citep{Paulin-Henriksson:2007ves, Massey:2012cz,Mandelbaum:2017jpr,Melchior:2012un}. These systematic calibration errors are parametrised in the shear signal through multiplicative and additive shear biases,
\begin{equation}
	\gamma^{\rm obs} = (1+m)\gamma^{\rm true} +c\,,
\end{equation}
where $m$ and $c$ are the multiplicative and additive biases, respectively. These biases can in principle be redshift- and scale-dependent. However, we assume them to be constant, as suggested for the multiplicative bias in \cite{Kitching:2019upd}, where a mean value was shown to be sufficient when scale variations are small. This approximation has also been widely adopted in the literature \citep{DES:2021vln,DES:2020lsz,DES:2021lsy}.
After the linear Kaiser-Squires reconstruction, the multiplicative shear bias propagates into the convergence field as
\begin{equation}
	\kappa^{\rm obs} = (1+m)\kappa_E \,.
\end{equation}
Note that the additive bias $c$ has been neglected in the convergence field, since the Kaiser--Squires reconstruction sets the $\ell=0$ mode to zero as a consequence of the mass-sheet degeneracy which leads to zero-mean mass maps. Under this definition, the multiplicative bias rescales the joint PDF along the convergence direction, following \cite{Barthelemy:2023mer},
\begin{equation}
	\label{eq:multiplicative_bias}
	\mathcal{P}^{\rm obs}(\delta_g,\kappa^{\rm obs}) = \frac{1}{1+m}\,\mathcal{P}\!\left(\delta_g,\kappa_E=\frac{\kappa^{\rm obs}}{1+m}\right)\,.
\end{equation}

For the joint PDF, the derivatives with respect to the multiplicative shear bias are computed from the fiducial prediction using Eq.~(\ref{eq:multiplicative_bias}), evaluated at $m=\pm\Delta m$. For the two-point correlation functions, the shear correlation functions and the tangential shear scale as $\xi_\pm^{ij}\rightarrow(1+m_i)(1+m_j)\,\xi_\pm^{ij}$ and $\gamma_t^{kj}\rightarrow(1+m_j)\,\gamma_t^{kj}$, while galaxy clustering is unaffected, so the derivatives with respect to $m_k$ are computed analytically.

Since the multiplicative bias simply rescales the convergence field, its only effect on the joint PDF is a broadening along the convergence direction for $m>0$, and a narrowing for $m<0$, while the galaxy clustering marginal remains unchanged. A value of $m=0.01$ increases the lens-source cross-covariance $\sigma_{g\kappa}$ and the convergence variance $\sigma^2_{\kappa_E}$ by $1\%$ and $2\%$ respectively. From Eq.~(\ref{eq:cond_mean_slope}), the slope of the conditional mean therefore decreases by $1\%$, as we can see in the right panel of Fig.~\ref{fig:marginal_derv}, while the correlation coefficient $\rho$ remains unchanged, since it is independent of the amplitude of the convergence field.

\subsection{Photometric redshift uncertainties}
\label{sec:redshift_uncertainties}

\begin{figure}
	\centering
	\begin{minipage}{0.5\textwidth}
		\centering
		\includegraphics[width=\linewidth]{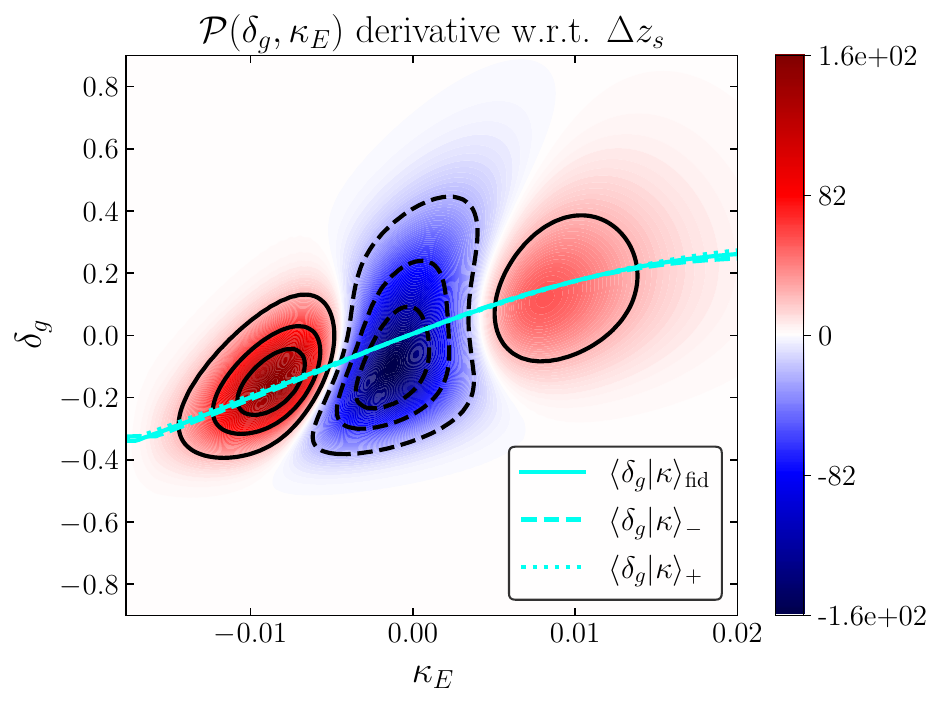}
	\end{minipage}\hfill
	\begin{minipage}{0.5\textwidth}
		\centering
		\includegraphics[width=\linewidth]{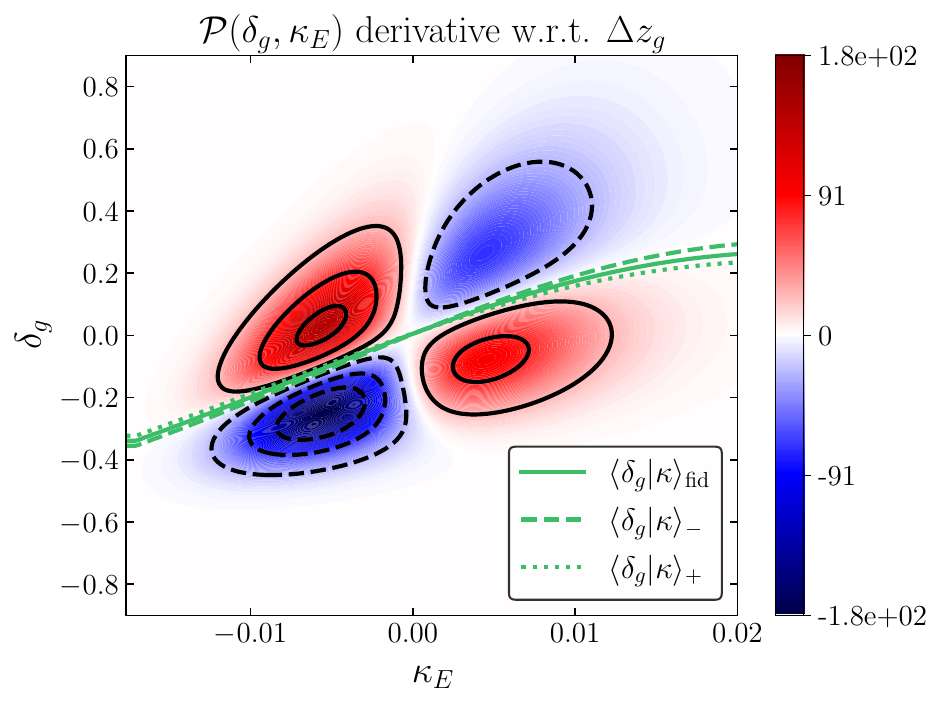}
	\end{minipage}
	\caption{Derivatives of the joint PDF, $\mathcal{P}(\delta_g,\kappa_E)$, with respect to a shift in the mean of the source redshift distribution, $\Delta z_s$ (left), and of the lens redshift distribution, $\Delta z_g$ (right), for a smoothing scale of $\theta=15.0\,$arcmin. The colour bars show the value of the derivative. The conditional mean $\langle\delta_g\mid\kappa_E\rangle$ is also shown for the fiducial model (solid line) and for the negative and positive shifts (dashed and dotted lines, respectively) used to compute the derivatives, $\Delta z_s=\pm0.06$ and $\Delta z_g=\pm0.03$.}
	\label{fig:Joint_derivative_dzs}
\end{figure}

We work with photometric samples, in which galaxies are observed in several photometric bands. The information from the different bands, particularly the observed colours and magnitudes, is used to estimate their redshifts. Unlike spectroscopic surveys, where the redshift of an individual galaxy can be measured with high precision, photometric surveys provide less precise redshift estimates, and the redshift distribution of each sample, $n(z)$, is correspondingly broad and uncertain.

Photometric redshift estimates are subject to several sources of uncertainty, including bias, scatter, and catastrophic outliers. If these uncertainties are not properly calibrated and accounted for in the analysis, they can bias the inferred cosmological parameters \citep{Mill:2025jlc, Euclid:2026rhl, Zhang:2025rxp}. In this work, we study how shifts in the mean of the redshift distributions impact the joint PDF and its degeneracies with the other systematics and cosmological parameters. We model these shifts as
\begin{equation}
	n_i(z) = n_i^{\rm true}(z-\Delta z_i)\,,
\end{equation}
where a positive $\Delta z_i$ shifts the distribution of sample $i$ towards higher redshift.

Shifting the mean of the redshift distributions modifies both the amplitude and the redshift dependence of the projected fields through the corresponding weighting kernels. Figure~\ref{fig:Joint_derivative_dzs} shows the derivatives of the joint PDF with respect to shifts in the mean source (left) and lens (right) redshift.

The source redshift derivative (left panel of Fig.~\ref{fig:Joint_derivative_dzs}) mainly affects the convergence direction, with a signature symmetric around the conditional mean $\langle\delta_g|\kappa_E\rangle$, and leaves the galaxy clustering marginal unchanged. Shifting the source distribution towards higher redshift moves the lensing kernel to larger distances and increases its amplitude, so that more structures along the line of sight contribute to the convergence. This increases the variance of the convergence field, while making it more Gaussian relative to its width, i.e. reducing its reduced skewness. Conversely, shifting it towards lower redshift reduces the variance, producing a narrower, more peaked convergence PDF. The change in the skewness can be seen from the asymmetry of the marginal $\mathcal{P}(\kappa_E)$ derivative in Fig.~\ref{fig:marginal_derv}. This behaviour is similar to that produced by changing $\Omega_{\rm m}$, as can be seen by comparing the left panel of Fig.~\ref{fig:Joint_derivative_dzs} with the derivative with respect to $\Omega_{\rm m}$ shown in Figure~4 of \cite{Friedrich:2025nao}. The conditional mean $\langle\delta_g|\kappa_E\rangle$ is only weakly affected by the source redshift shift (Fig.~\ref{fig:marginal_derv}). A shift of $\Delta z_s=0.01$ towards higher redshift increases both the lens-source cross-covariance and the convergence variance, by about $1.5\%$ and $1.8\%$ respectively, while the variance of the galaxy field remains unchanged. Since the slope of the conditional mean is set by the ratio of the cross-covariance to the convergence variance (see Eq.~(\ref{eq:cond_mean_slope})), these two responses largely compensate each other, and the slope decreases by only about $0.3\%$, while the lens-source correlation coefficient increases by about $0.6\%$.

The lens-redshift derivative (right panel of Fig.~\ref{fig:Joint_derivative_dzs}) exhibits the response expected from the galaxy-clustering marginal. Shifting the lens redshift distribution towards higher redshift decreases the variance of the projected galaxy-density field, both because matter fluctuations are smaller at earlier cosmic times and because a fixed angular smoothing scale corresponds to larger physical scales, resulting in a more Gaussian projected density field, as previously observed for spectroscopic tracers in \cite{Gould:2024sve}. The narrower PDF redistributes probability from the tails towards $\delta_g \simeq 0$, generating the prominent positive region around $\delta_g \approx 0$ and two negative regions at larger $|\delta_g|$. Since the weak-lensing marginal is largely unaffected by changes in the lens redshift distribution, these positive and negative contributions must compensate when integrating over $\delta_g$ at fixed $\kappa_E$, which explains the additional positive structure visible in the derivative. In addition, shifting the lens redshift distribution changes its overlap with the weak-lensing kernel and therefore the galaxy-convergence cross-correlation. A shift of $\Delta z_g=0.01$ towards higher redshift decreases the lens-source cross-covariance by about $2.6\%$, while the convergence variance remains unchanged. In contrast to the source redshift case, there is therefore no compensation, and the slope of the conditional mean decreases by about $2.6\%$ (Fig.~\ref{fig:marginal_derv}). The lens-source correlation coefficient decreases by about $1.9\%$, which is visible as a change in the orientation of the joint PDF.

\subsection{Intrinsic alignments}
We now turn to the astrophysical systematics. Galaxy shapes are influenced by the gravitational forces of the structures in which they form and reside, driven by the local cosmic tidal field. Intrinsic alignments (IA) are physical correlations between the shapes of neighbouring galaxies that arise from those external tidal forces and contaminate cosmic shear measurements. Their underlying physics is not yet fully understood and depends on galaxy type, making it a significant challenge for the interpretation of shear observations \citep{Lamman:2023hsj,LSSTDarkEnergyScience:2025eza}.

To model the impact of IA as described by the non-linear alignment model presented in section~\ref{sec:IA_simulations} we assume intrinsic alignment ellipticity is modelled as a linear response to the non-linear tidal field. The density contrast is expressed as an effective bias expansion \citep{Blazek:2015lfa}
\begin{equation}
	\delta_{\rm IA}(\chi \bm{\theta},\chi) = A(z)\delta(\chi \bm{\theta},\chi)\,,
\end{equation}
where $A(z)$ is the IA amplitude defined in Eq.~(\ref{eq:NLA_infusion}). Its contribution to the convergence is then
\begin{equation}
	\kappa_{\rm IA}(\chi \bm{\theta},\chi) = \int_{0}^{\infty} \, d\chi n(z(\chi))\delta_{IA}(\chi \bm{\theta},\chi)\,.
\end{equation}
We then include the effect of the NLA intrinsic alignments following the prescription of \cite{Barthelemy:2023mer}, in which the weak-lensing kernel is modified according to
\begin{equation}
	\label{eq:IA_kernel}
	w_{\kappa}(\chi) \rightarrow w_{\kappa}(\chi) + A(z)n(z)\,.
\end{equation}
Since the weak-lensing kernel enters the CGF through the line-of-sight projection, this modification propagates consistently to the full hierarchy of projected cumulants. The IA contribution therefore affects not only the variance of the convergence field but also its higher-order moments and reduced cumulant through the modified projection kernel.

\begin{figure}
	\centering
	\includegraphics[width=\textwidth]{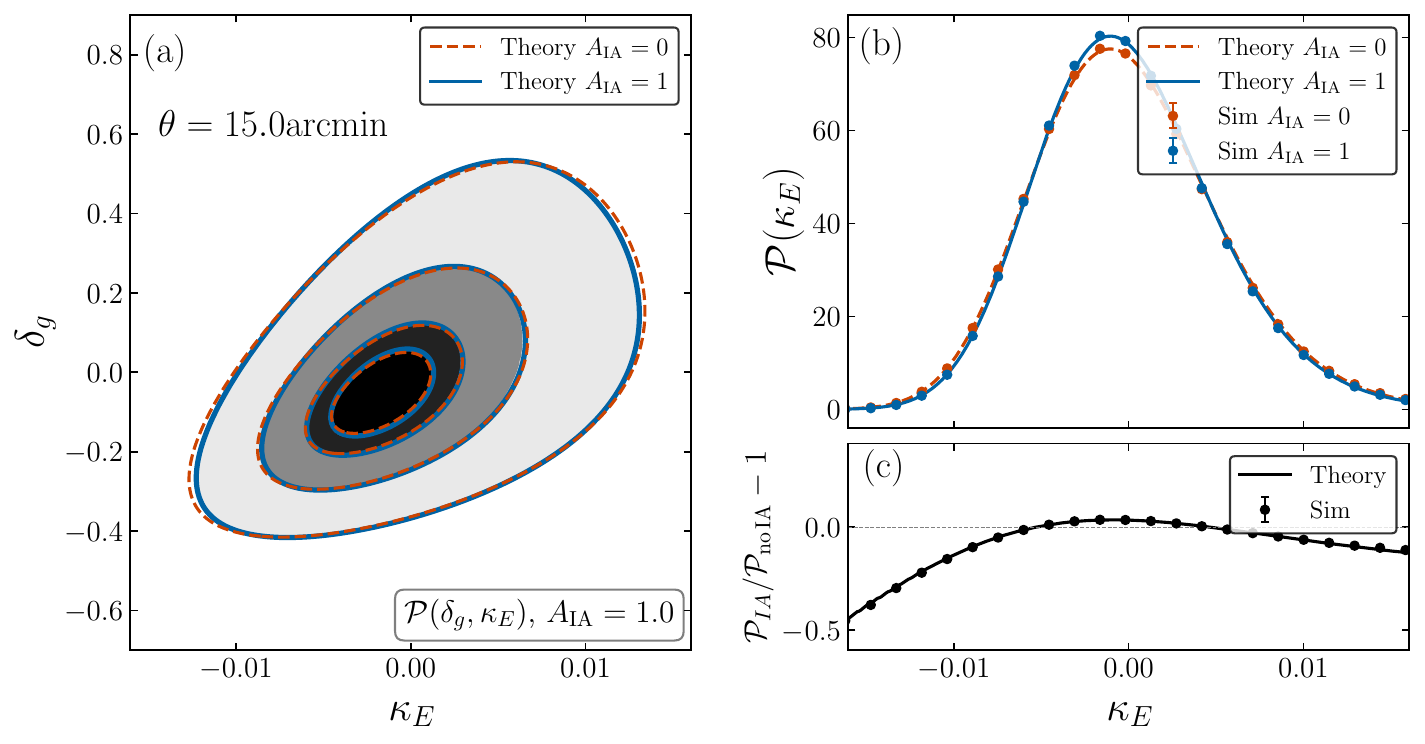}
	\caption{Validation of the joint PDF $\mathcal{P}(\delta_g,\kappa_E)$ including intrinsic alignments (IA) using the CosmoGridV1 simulations, for a smoothing scale of $15.0$\,arcmin. (a) Joint PDF for an IA amplitude $A_{\rm IA}=1$ measured from the simulated convergence maps (grey filled contours), compared with the theoretical predictions for $A_{\rm IA}=1$ (solid blue lines) and, for reference, $A_{\rm IA}=0$ (dashed orange lines). (b) Convergence PDF, $\mathcal{P}(\kappa_E)$, obtained by marginalising the joint PDF over $\delta_g$, for $A_{\rm IA}=0$ (orange) and $A_{\rm IA}=1$ (blue). Lines show the theoretical predictions (dashed for $A_{\rm IA}=0$, solid for $A_{\rm IA}=1$) and points show the simulation measurements, with error bars giving the error on the mean over the realisations. (c) Fractional difference between the convergence PDFs with and without IA, $\mathcal{P}_{\rm IA}/\mathcal{P}_{\rm no\,IA}-1$, for the simulations (black points) and the theoretical prediction (black solid line).}
	\label{fig:Joint_CosmoGrid_IA}
\end{figure}

Figure~\ref{fig:Joint_CosmoGrid_IA} presents the validation of the joint PDF including intrinsic alignments against the CosmoGridV1 simulations (see section~\ref{sec:IA_simulations}), for a smoothing scale of $15.0\,$arcmin. Panel (a) shows the joint PDF $\mathcal{P}(\delta_g,\kappa)$ for an NLA amplitude $A_{\rm IA}=1$, computed for the CosmoGridV1 fiducial cosmology using the non-tomographic source redshift distribution and the redshift distribution of the lens bin 2. The accuracy of the prediction including IA is comparable to that found for the joint PDF without IA in Figure~\ref{fig:Joint_CosmoGrid}, indicating that including the NLA contribution does not degrade the performance of the model. Panel (b) shows the convergence PDF, $\mathcal{P}(\kappa_E)$, obtained by marginalising the joint PDF over $\delta_g$, compared with the simulation measurements both without intrinsic alignments ($A_{\rm IA}=0$) and with infused intrinsic alignments ($A_{\rm IA}=1$); we find good agreement between the theoretical predictions and the measurements in both cases. Panel (c) shows the fractional difference between the convergence PDFs with and without IA. The theoretical prediction reproduces the IA-induced change measured in the simulations, showing that the NLA model correctly captures the impact of intrinsic alignments on the one-point convergence statistics.
{}

To quantify the sensitivity of the joint PDF to the intrinsic-alignment amplitude, we predict the joint PDF for $A_{\rm IA}=\pm 0.5$ and compute finite-difference derivatives according to Eq.~(\ref{eq:derivative}). The resulting derivative is shown in Fig.~\ref{fig:Joint_CosmoGrid_derivative_IA} in Appendix~\ref{app:More_derivatives}. Since $A(z)<0$ for $A_{\rm IA}>0$, the modification of the lensing kernel in Eq.~(\ref{eq:IA_kernel}) effectively reduces the lensing efficiency of the source sample, with the largest impact at low redshift. Since the derivative is evaluated around $A_{\rm IA}=0$, contributions quadratic in $A_{\rm IA}$ vanish at first order, and the response is driven entirely by the cross term between the lensing kernel and the IA term. As a consequence, increasing $A_{\rm IA}$ decreases the variance of the convergence field, leading to a narrower convergence PDF with a higher central amplitude. This produces the positive derivative in the central region of the joint PDF, while the negative derivative in the tails reflects the corresponding loss of probability there, as required by the normalisation of the PDF. The effect is most visible along the convergence direction and is consistent with the changes in the marginal convergence PDF shown in Fig.~\ref{fig:Joint_CosmoGrid_IA}(c) and with the marginal derivative in Fig.~\ref{fig:marginal_derv}.

We additionally compare the effect of IA on the second moments of the predicted joint PDF, $\sigma^2_{\kappa_E}$, $\sigma^2_g$ and $\sigma_{g\kappa}$. Because the IA kernel follows the source redshift distribution, the IA term also correlates directly with the lens galaxy field wherever the source and lens distributions overlap, and therefore modifies $\sigma_{g\kappa}$. Around $A_{\rm IA}=0$, the lens-source cross-covariance decreases by about $6\%$ per unit $A_{\rm IA}$, comparable to the $6.5\%$ decrease of the convergence variance, while the variance of the galaxy field is unaffected. As in the source redshift case, these two responses largely cancel in Eq.~(\ref{eq:cond_mean_slope}), changing the slope of the conditional mean by less than $1\%$. This explains why the slope remains nearly unchanged when varying $A_{\rm IA}$ (Fig.~\ref{fig:marginal_derv}), even though the lens-source cross-covariance itself is affected, in contrast to the lens redshift shift, for which there is no such compensation.

\subsection{Baryonic effects}

Baryonic feedback is a leading small-scale systematic for weak lensing and, to a lesser extent, for galaxy clustering \citep[see][for a review]{Chisari:2019tus}. Energy injected by active galactic nuclei \citep[AGN; e.g.][]{vanDaalen:2011xb, Schaye:2023jqv} and by stellar winds and supernovae \citep[e.g.][]{Schaye:2009bt} heats gas and expels it from haloes, counteracting the cooling and star formation that concentrate baryons in halo centres \citep[e.g.][]{Rudd:2007zx}. The dark matter, in turn, responds gravitationally to this redistribution of the baryons \citep[e.g.][]{Duffy:2010hf, Arico:2019ykw}. As a result, the matter power spectrum is suppressed with respect to the dark-matter-only (DMO) one by roughly 10--30\% at $k \sim 1$--$10\,h\,{\rm Mpc}^{-1}$, depending on the feedback strength, and enhanced at $k > 10\,h\,{\rm Mpc}^{-1}$ by cooling and star formation \citep[e.g.][]{vanDaalen:2011xb, Salcido:2023etz}. For weak-lensing two-point statistics, this effect is partly degenerate with $S_8=\sigma_8 \sqrt{\Omega_{\rm m}/0.3}$, the neutrino mass and intrinsic alignments \citep[e.g.][]{DES:2024iny, Arico:2023ocu}.

Baryonic feedback also modifies the non-Gaussian statistics of the lensing field \citep[e.g.][]{Broxterman:2023zfn, Grandon:2024pek}. Hydrodynamical simulations suggest that, once the convergence is normalised by its standard deviation, the residual impact of baryonic feedback on its PDF is small for smoothing scales $\geq 5'$ \citep{Thiele:2023gqr,Barthelemy:2023mer}. In this approximation, baryonic effects are included in the convergence PDF through a variance rescaling \citep{Barthelemy:2023mer},
\begin{equation}
	\mathcal{P}_{\rm b}(\kappa_{\rm b}) = \frac{\sigma_{\rm DMO}}{\sigma_{\rm b}}\,
	\mathcal{P}_{\rm DMO}\!\left(\kappa = \kappa_{\rm b}\,
	\frac{\sigma_{\rm DMO}}{\sigma_{\rm b}}\right),
	\label{eq:pdf_baryons}
\end{equation}
where $\sigma_{\rm DMO}$ and $\sigma_{\rm b}$ are the standard deviations of the smoothed convergence without and with baryons. Equation~\eqref{eq:pdf_baryons} is equivalent to $\kappa_{\rm b} = (\sigma_{\rm b}/\sigma_{\rm DMO})\,\kappa$, a rescaling of the convergence with the same form as the multiplicative shear bias of Eq.~\eqref{eq:multiplicative_bias}, with 
$m \rightarrow \tilde m =m(\sigma_{\rm b}/\sigma_{\rm DMO}-1)$ in each tomographic bin and at each smoothing scale. Under this prescription, baryonic feedback is therefore degenerate with $m$ and can be absorbed by that parameter. Similarly, for photometric clustering the effect is largely absorbed by the galaxy bias parameters. For these reasons we do not include baryonic effects explicitly in the subsequent analysis. We leave for future work a description of baryonic effects at the level of the matter field applied consistently to both samples, which can then be tested with Stage-IV survey data.

\section{Response of the PDF to key parameters}
\label{sec:derivatives}

\begin{figure*}
	\centering
	\includegraphics[width=0.32\textwidth]{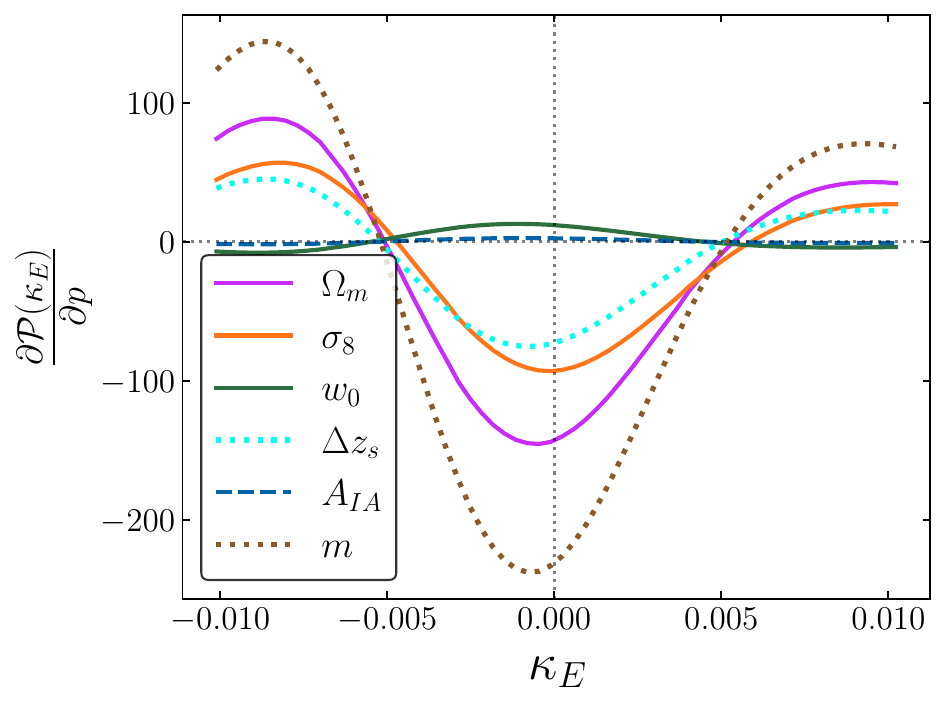}
	\hfill
	\includegraphics[width=0.32\textwidth]{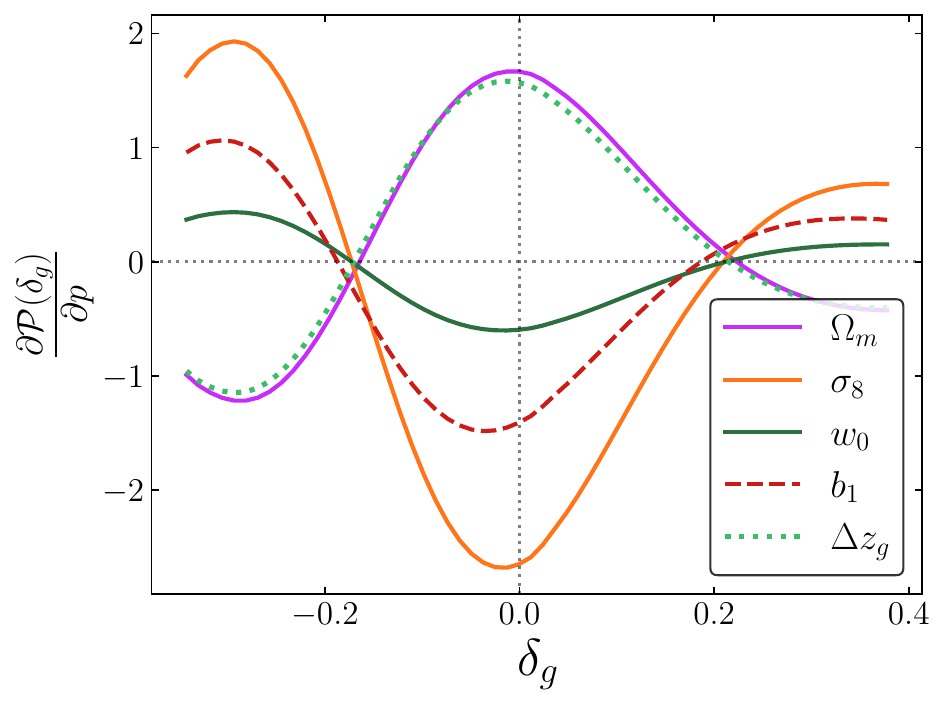}
	\hfill
	\includegraphics[width=0.32\textwidth]{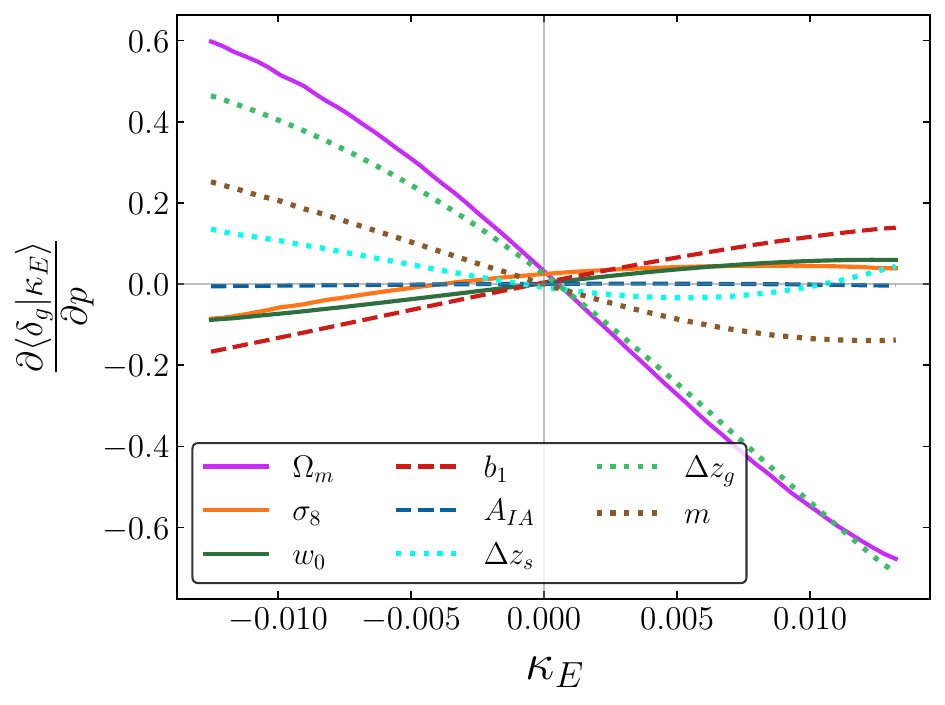}
	\caption{Derivatives of the marginal statistics entering the joint PDF analysis, the non-tomographic convergence PDF $\mathcal{P}(\kappa_E)$ (left), the lens bin 2 galaxy-density PDF $\mathcal{P}(\delta_g)$ (middle) and the conditional mean $\langle \delta_g \mid \kappa_E\rangle$ (right), with respect to $\Omega_{\rm m}$ (purple), $\sigma_8$ (orange), $w_0$ (dark green), $b_1$ (red dashed), $A_{\rm IA}$ (dark blue dashed), $\Delta z_g$ (light green dotted), $\Delta z_s$ (cyan dotted) and $m$ (brown dotted), for a smoothing scale of $\theta=15.0\,$arcmin.}
	\label{fig:marginal_derv}
\end{figure*}

\begin{figure}
	\centering
	\includegraphics[width=0.5\textwidth]{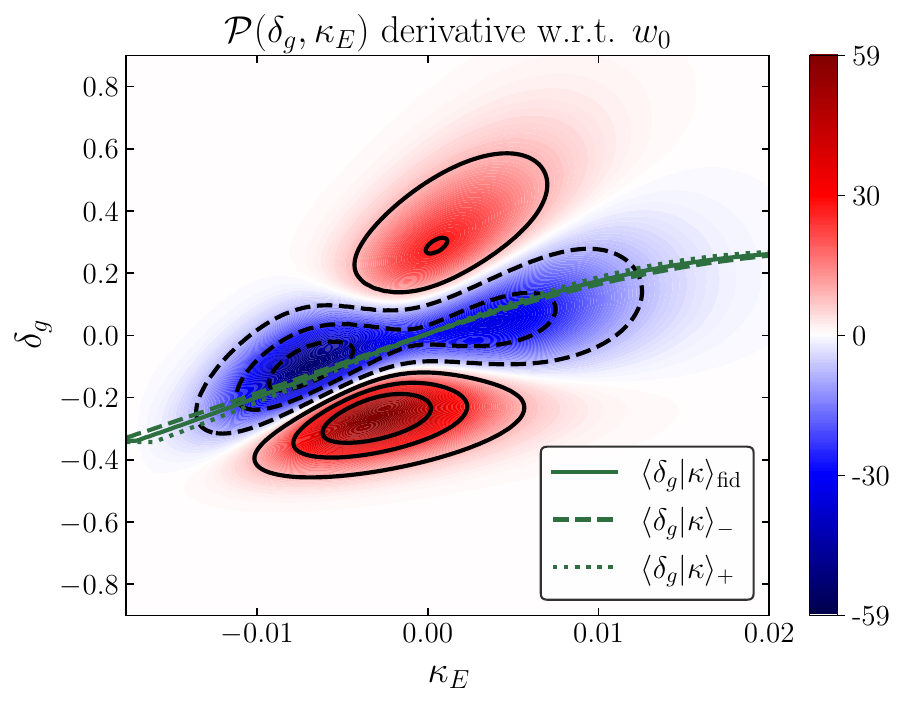}
	\caption{Derivative of the joint PDF, $\mathcal{P}(\delta_g,\kappa_E)$, with respect to $w_0$, for a smoothing scale of $\theta=15.0\,$arcmin. The colour bar shows the value of the derivative. The conditional mean $\langle\delta_g\mid\kappa_E\rangle$ is also shown for the fiducial model (solid line) and for the positive and negative shifts used to compute the derivative (dashed and dotted lines, respectively).}
	\label{fig:Joint_derivative_w0}
\end{figure}

The joint PDF $\mathcal{P}(\delta_g,\kappa_E)$ can be largely summarised by its two marginals, $\mathcal{P}(\kappa_E)$ and $\mathcal{P}(\delta_g)$, and by the conditional mean $\langle\delta_g|\kappa_E\rangle$, which encodes the correlation between the lens and source fields. Their derivatives are useful for understanding the behaviour of the joint PDF derivatives shown in section \ref{sec:Modelling_Observational_Systematics}. Figure~\ref{fig:marginal_derv} shows their derivatives with respect to all the parameters considered in this work. The galaxy-density marginal is insensitive to the parameters of the source sample, $A_{\rm IA}$, $\Delta z_s$ and $m$, which only affect the convergence marginal and the conditional mean. Conversely, the convergence marginal is insensitive to the parameters of the lens sample, the galaxy bias $b_1$ and the photometric redshift shift $\Delta z_g$, which only affect the galaxy-density marginal and the conditional mean.

As an example, we discuss in detail the derivatives with respect to the dark energy equation of state $w_0$. Increasing $w_0$ increases the variance of $\delta_g$ and decreases that of $\kappa_E$. In the linear regime, the variance of the density field in a cylinder of comoving radius $R_\theta=\chi(z)\,\theta$ scales as $\sigma^2_{\rm cyl}(z,R_\theta)\propto D^2(z)\,\sigma^2_{\rm L}(R_\theta)$ \citep{Boyle:2020bqn, Castiblanco:2024xnd}, so that $w_0$ enters both through the linear growth factor and through the comoving distance. At fixed $\sigma_8$, a less negative $w_0$ increases $D(z)$ at the redshift of the lens sample and reduces $\chi(z)$, so that the aperture probes smaller scales. Both effects increase the variance of the projected galaxy density. For the convergence, $w_0$ additionally enters through the lensing kernel, since the reduced distances lower the lensing efficiency and the projected volume along the line of sight. This reduction outweighs the enhanced growth and the smaller scales probed, leading to a smaller convergence variance. The lens-source cross-covariance barely responds to $w_0$, so that the reduced convergence variance is not compensated and the slope of the conditional mean $\langle\delta_g|\kappa_E\rangle$ increases with respect to the fiducial model, by about $7\%$ for an increase of $0.2$ in $w_0$, as shown in the right panel of Figure~\ref{fig:marginal_derv}.

These changes in the marginals and the conditional mean are visible in the derivative of the joint PDF in Figure~\ref{fig:Joint_derivative_w0}. The derivative shows a negative band that follows the conditional mean and extends to large $|\kappa_E|$, and two positive regions above and below it that are confined to $|\kappa_E|\lesssim0.005$. At fixed convergence, probability is therefore redistributed away from the conditional mean, broadening the distribution along the galaxy-density direction. Integrating over $\kappa_E$ leaves a negative contribution around $\delta_g\simeq0$ and positive ones at $|\delta_g|\gtrsim0.2$, consistent with the larger variance of $\delta_g$. Integrating over $\delta_g$, the positive regions dominate near $\kappa_E\simeq0$, whereas only the negative band contributes at large $|\kappa_E|$, which results in a narrower convergence PDF. The steeper conditional mean appears as a slight tilt of the pattern, with the lower positive region displaced towards negative $\kappa_E$ and the upper one towards positive $\kappa_E$. The two positive regions are also asymmetric, the one at negative $\delta_g$ being more compact and of larger amplitude than the one at positive $\delta_g$. The response to changing $w_0$ complements previous results for the cosmological parameters $\Omega_{\rm m}$ and $\sigma_8$ displayed in Figure~4 of~\cite{Friedrich:2025nao}.

\section{Forecasts}
\label{sec:Forecasts}

We quantify the constraining power of the joint PDF $\mathcal{P}(\delta_g,\kappa_E)$ in the presence of intrinsic alignments, redshift shifts in the lens and source samples and multiplicative shear bias, and compare it with that of the standard $3\times2$-point correlation functions and with the combination of the two statistics. We first present Fisher forecasts, which provide our baseline results, and then use the derivative approximation for likelihoods (DALI) to test the linearisation of the response (Gaussian posterior approximation) on which they rely.

\subsection{Fisher Forecasts}
\label{sec:Fisher_Analysis}

The Fisher formalism provides an estimate of the expected parameter uncertainties around a fiducial cosmological model by describing the linear response of the observables to small variations of the model parameters. Assuming a Gaussian likelihood and a parameter-independent covariance matrix, the Fisher matrix is given by
\begin{equation}
	\label{eq:Fisher_matrix}
	F_{\alpha\beta} =\frac{\partial D_i}{\partial p^{\alpha}}(C^{-1})_{ij}\frac{\partial D_j}{\partial p^{\beta}}\,,
\end{equation}
where $D_i$ denotes the corresponding data vector components, $(C^{-1})_{ij}$ are the components of the inverse of the data covariance matrix and $p^{\alpha}$ are the model parameters.

We consider three cosmological parameters, $\Omega_{\rm m}$, $\sigma_8$, and $w_0$, together with one linear galaxy-bias parameter per lens bin $b_{1,k}$, the intrinsic-alignment amplitude $A_{\rm IA}$, the shifts in the lens and source redshift distributions, parametrised by $\Delta z_{g,k}$ and $\Delta z_{s,k}$, and the multiplicative shear bias of each source bin, $m_k$, where the subscript $k$ denotes the tomographic redshift bin. The derivatives are computed using finite differences as shown in Eq.~(\ref{eq:derivative}), with the step sizes summarised in Table~\ref{tab:step_size}. The steps for $w_0$, $A_{\rm IA}$ and the redshift shifts were chosen such that both the first- and second-order derivatives are numerically stable. The second derivatives become noisy for smaller steps, while we have verified that the first derivatives with respect to these parameters are unchanged when smaller steps are used, so that the Fisher results do not depend on this choice. For the tomographic analyses, the steps for $w_0$, $A_{\rm IA}$ and the redshift shifts are of the same order as the forecasted $1\sigma$ uncertainties, but larger by factors between three and eight.

\begin{table}
	\centering
	\setlength{\tabcolsep}{3pt}
	\begin{tabular}{ccccccccc}
		\toprule
		$\boldsymbol{p}$ & $\Omega_{\rm m}$ & $\sigma_{8}$ & $w_{0}$ & $b_{1,k}$ & $A_{\rm IA}$ & $\Delta z_{g,k}$ & $\Delta z_{s,k}$ & $m_k$ \\
		\midrule
		$\Delta p$ & $0.013$ & $0.042$ & $0.2$ & $0.05\,b_{1,k}$ & $0.5$ & $0.03$ & $0.06$ & $0.05$ \\
		\bottomrule
	\end{tabular}
	\caption{Step sizes $\Delta p$ used to compute the finite-difference derivatives, evaluated at $p_{\rm fid}\pm\Delta p$. For $\Omega_{\rm m}$, $\sigma_8$ and the linear galaxy bias, the step corresponds to $5\%$ of the fiducial value, and for $w_0$ to $20\%$. }
	\label{tab:step_size}
\end{table}

In the case of the joint PDF, the theoretical and simulation data vectors are obtained by rebinning the 2D PDF histogram onto a coarser $10\times10$ grid. We retain only the central region enclosing $95\%$ of the total probability, corresponding approximately to the $2\sigma$ bulk of the distribution where the theoretical predictions remain accurate. Finally, we flatten the result into a one-dimensional vector $\bm{D}_{\mathcal{P}(\delta_g,\kappa_E)}$.

The $3\times2$-PCF data vector is constructed from the combination
\begin{equation}
	\bm{D}_{3\times2{\rm PCF}} = \{\xi_{gg}^{ij}(\theta), \gamma_{\rm t}^{ij}(\theta), \xi_{+}^{ij}(\theta), \xi_{-}^{ij}(\theta)\}\,,
\end{equation}
which includes all relevant lens-lens, lens-source, and source-source tomographic combinations, as determined by the overlap between the lens redshift distributions and the weak-lensing kernel; the specific tomographic bins entering $\bm{D}_{3\times2{\rm PCF}}$ depend on the setup considered, as detailed below. All two-point statistics are measured in logarithmically spaced angular bins. For the shear correlation functions, we use seven bins with centres in the range $[26.2,214.0]\,\mathrm{arcmin}$ for $\xi_+$, and five bins with centres in the range $[52.4,214.0]\,\mathrm{arcmin}$ for $\xi_-$. For galaxy clustering, $\xi_{gg}$, we use seven bins with centres in the range $[18.6,150.6]\,\mathrm{arcmin}$, and for the tangential shear, $\gamma_t$, five bins with centres in the range $[37.2,150.6]\,\mathrm{arcmin}$. These scales are selected such that the difference between the theoretical predictions and the mean of the CosmoGridV1 measurements lies within the $1\sigma$ uncertainty expected for a first-data-release Stage-IV survey, as shown in Appendix~\ref{app:3x2pt}, where the theoretical modelling is described. We also perform a combined analysis of the joint PDF and the $3\times2{\rm PCF}$ data vectors.

The data covariance is computed from the simulations as
\begin{equation}
	C_{ij} = \frac{1}{N_{\rm sim}-1}\sum_{n=1}^{N_{\rm sim}} \left(D^n_i-\bar{D}\right)\left(D^n_j-\bar{D}\right)
\end{equation}
where $\bar{D}$ is the mean data vector averaged over $N_{\rm sim} = 1600$ realizations.
Since the covariance matrix is estimated from a finite number of realizations, it is affected by numerical noise which propagates to its inverse and the resulting Fisher matrix. To account for this effect, we apply the Sellentin--Heavens correction to the parameter covariance, $F^{-1} \rightarrow sF^{-1}$ \citep{Sellentin:2016psv}, with
\begin{equation}
	s = \frac{N_{\rm sim}-1}{N_{\rm sim}-N_s+N_p-1}
\end{equation}
where $N_s$ is the length of the data vector, and $N_p$ is the number of parameters included in the forecast.

\begin{figure*}
	\centering
	\includegraphics[width=\textwidth]{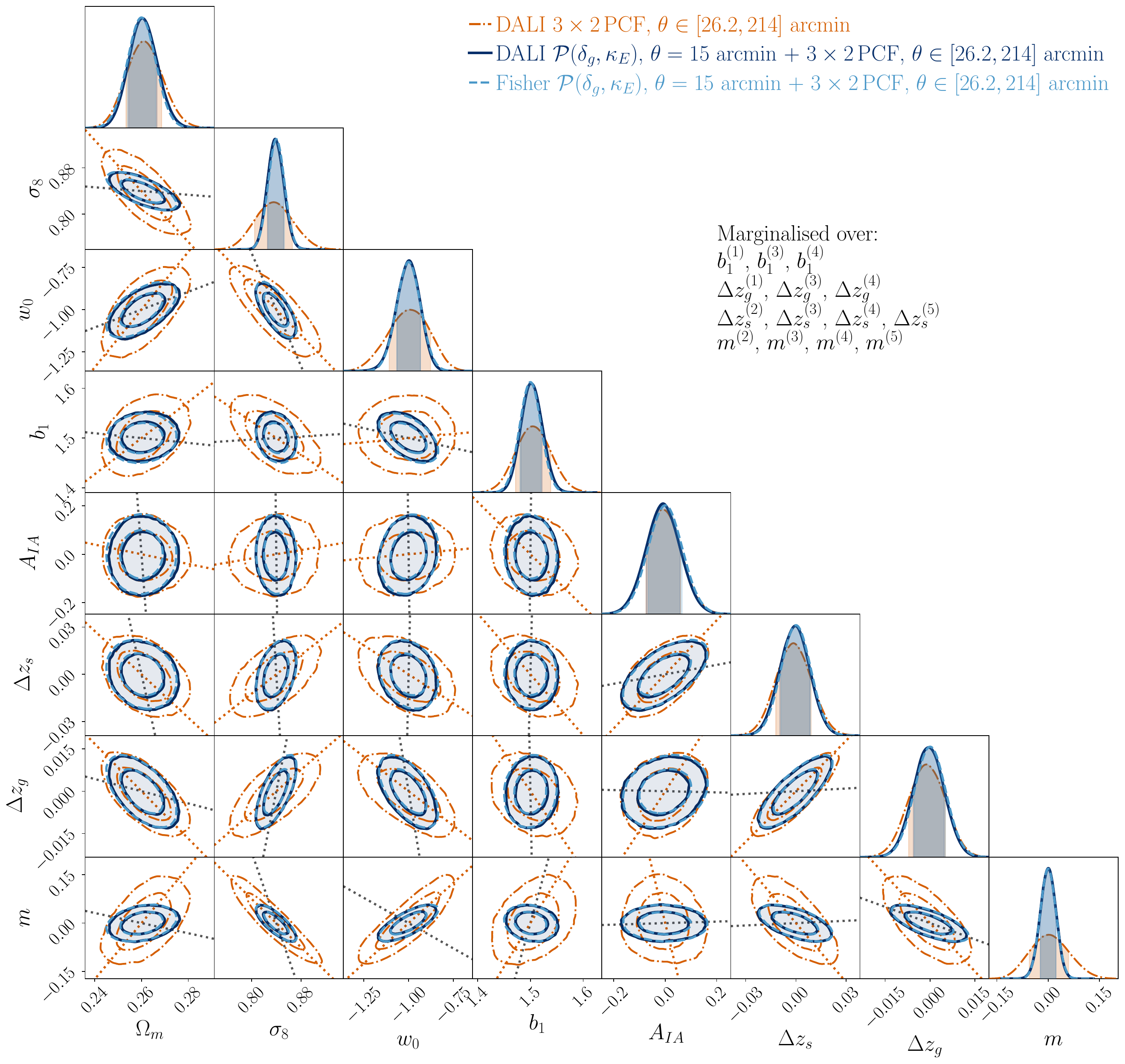}
	\caption{Constraints for the tomographic $3\times2{\rm PCF}$ analysis with $\theta\in[26.2,214]\,$arcmin, considering four lens redshift bins and five equipopulated source redshift bins, and for its combination with the joint PDF $\mathcal{P}(\delta_g,\kappa_E)$, evaluated for a smoothing scale of $\theta=15\,\mathrm{arcmin}$. We show the DALI posterior of the $3\times2{\rm PCF}$ (dash-dotted orange contours), the DALI posterior of the combination (solid dark blue contours, shaded) and the Fisher forecast for the combination (dashed light blue contours). The contours show the marginalised constraints on the cosmological and systematic parameters $\{\Omega_{\rm m},\sigma_8,w_0,b_1,A_{\rm IA},\Delta z_s,\Delta z_g,m\}$, where $b_1$ and $\Delta z_g$ refer to lens bin 2, and $\Delta z_s$ and $m$ to the non-tomographic source sample. The galaxy bias and redshift shifts of the remaining lens bins, and the source redshift shifts and multiplicative biases $\{b_{1,1},b_{1,3},b_{1,4},\Delta z_{g,1},\Delta z_{g,3},\Delta z_{g,4},\Delta z_{s,2},\Delta z_{s,3},\Delta z_{s,4},\Delta z_{s,5},m_2,m_3,m_4,m_5\}$, are marginalised over and not shown. The dotted lines show the degeneracy directions of the joint PDF alone (grey) and of the $3\times2{\rm PCF}$ alone (orange).}
	\label{fig:Fisher_cosmo}
\end{figure*}

In Figure~\ref{fig:Fisher_single_bin} in Appendix~\ref{app:Fisher_single_bin} we demonstrate that, for a single lens and source bin, the joint PDF alone provides tighter constraints than the $3\times2{\rm PCF}$ on all parameters except $\Omega_{\rm m}$, and that their combination further strengthens the constraints.
\begin{table}
	\centering
	\setlength{\tabcolsep}{3pt}
	\begin{tabular}{lcccccccc}
		\toprule
		& $\Omega_{\rm m}$ & $\sigma_8$ & $w_0$ & $b_1$ & $A_{\rm IA}$ & $\Delta z_g$ & $\Delta z_s$ & $m$ \\
		\midrule
		$\sigma_{3\times2}\,/\,\sigma_{3\times2+\mathcal{P}}$
		& 1.4 & 2.6 & 1.9 & 1.7 & 1.0 & 1.3 & 1.3 & 2.8 \\
		\bottomrule
	\end{tabular}
	\caption{Improvement factors in the marginalised parameter constraints, defined as the ratio of the $1\sigma$ uncertainty from the tomographic $3\times2{\rm PCF}$ alone, $\sigma_{3\times2}$, to that from its combination with the joint PDF $\mathcal{P}(\delta_g,\kappa_E)$, $\sigma_{3\times2+\mathcal{P}}$. The joint PDF uses the non-tomographic source sample and tomographic bin 2 of the lens sample, while the $3\times2{\rm PCF}$ includes all tomographic source and lens bins, marginalising over the parameters of the additional bins (see Fig.~\ref{fig:Fisher_cosmo}).}
	\label{tab:relative_improvement}
\end{table}

Since a fully tomographic joint PDF would considerably lengthen the data vector and largely duplicate the Gaussian information already captured by the $3\times2{\rm PCF}$, we combine the fully tomographic $3\times2{\rm PCF}$ with the joint PDF for one tomographic configuration. The $3\times2{\rm PCF}$ part of the data vector includes four tomographic lens bins and five equipopulated source redshift bins, as shown in Figure~\ref{fig:nz}. For the joint PDF $\mathcal{P}(\delta_g,\kappa_E)$ part of the data vector, we use lens bin 2 and the non-tomographic source sample. We include the impact of intrinsic alignments through a single NLA amplitude $A_{\rm IA}$ shared by all source bins and the non-tomographic distribution. For each lens bin, we assume a linear galaxy bias with fiducial values given in Table~\ref{tab:bias}, and we marginalise over the galaxy bias and redshift shift parameters of the lens bins not probed by the joint PDF, $\{b_{1,1},b_{1,3},b_{1,4},\Delta z_{g,1},\Delta z_{g,3},\Delta z_{g,4}\}$. 

For the tomographic $3\times2{\rm PCF}$, we rewrite the source redshift shifts and multiplicative biases of the five bins in terms of the corresponding non-tomographic parameters, $\Delta z_s$ and $m$, which are shared with the joint PDF, and four additional parameters each, $\{\Delta z_{s,2},\dots,\Delta z_{s,5},m_2,\dots,m_5\}$, over which we marginalise (see Appendix~\ref{app:tomo_params}).

In Figure~\ref{fig:Fisher_cosmo} we present the Fisher contours for the tomographic $3\times2{\rm PCF}$ analysis and its combination with the joint PDF $\mathcal{P}(\delta_g,\kappa_E)$ for a smoothing scale of $15\,\mathrm{arcmin}$, together with the degeneracy directions of each statistic alone. Adding the joint PDF tightens the constraints on all model parameters, since the two statistics respond differently to the cosmological and nuisance parameters, which results in different degeneracy directions. The improvement factors with respect to the $3\times2{\rm PCF}$ are $\{2.81,2.62,1.94,1.66,1.35,1.28,1.28,1.04\}$ for $\{m,\sigma_8,w_0,b_1,\Omega_{\rm m},\Delta z_g,\Delta z_s,A_{\rm IA}\}$, respectively.

The largest gains are obtained for the multiplicative shear bias $m$ and clustering amplitude $\sigma_8$ (Table~\ref{tab:relative_improvement}). In the $3\times2{\rm PCF}$, the multiplicative bias and $\sigma_8$ are degenerate, since both modify the amplitude of the lensing signal in a similar way. While both parameters increase the variance of the convergence, the $m$-rescaling of the convergence also changes its reduced cumulants, whereas these are nearly independent of $\sigma_8$, which allows the joint PDF to break this degeneracy. Similarly, the linear galaxy bias rescales the galaxy density contrast and therefore changes its reduced cumulants, which allows the joint PDF to separate $b_1$ from $\sigma_8$, improving its constraint by a factor of $1.7$.

The gains for $w_0$ and $\Omega_{\rm m}$ show that the joint PDF also helps to break the remaining cosmological degeneracies, while the redshift shifts $\Delta z_g$ and $\Delta z_s$ improve only mildly, by a factor of $1.3$. The improvement for $A_{\rm IA}$ is marginal, since the tomographic $3\times2{\rm PCF}$ already exploits the redshift dependence of the intrinsic-alignment contamination, whose relative impact is largest for the low-redshift source bins, through the correlations between source bins. The improvement of the combined analysis therefore comes mainly from breaking the degeneracies between the cosmological and the systematic parameters, in particular between $\sigma_8$ and $m$, and not from a direct calibration of the redshift distributions or of the intrinsic alignments. 

We note that a single IA amplitude shared by all source bins is a simplifying assumption, and a more flexible, redshift-dependent IA model is left for future work. Introducing additional IA parameters would degrade the $3\times2{\rm PCF}$ constraints relative to the non-tomographic joint PDF, but is unlikely to qualitatively change the gains from including the additional non-Gaussian information of the joint PDF.

We quantify the joint cosmological constraining power using the Figure of Merit (FoM), originally introduced for dark energy constraints \citep{Albrecht:2006um}, after marginalising over all other parameters. For a subset of parameters $\bm{p}$, we define
\begin{equation}
	{\rm FoM}_{\bm{p}} = \frac{1}{\sqrt{\det c_{\bm{p}}}}\,, \qquad c = F^{-1}\,,
\end{equation}
where $c_{\bm{p}}$ denotes the marginalised covariance matrix of the parameters $\bm{p}$. Taking the $3\times2{\rm PCF}$ analysis as the baseline, we compute the ratio
\begin{equation}
	R_{\rm FoM}^{\bm{p}} = \frac{{\rm FoM}_{\bm{p}}^{\mathcal{P}(\delta_g,\kappa_E)+3\times2{\rm PCF}}}{{\rm FoM}_{\bm{p}}^{3\times2{\rm PCF}}}\,.
\end{equation}
For the three cosmological parameters, $\bm{p}=\{\Omega_{\rm m},\sigma_8,w_0\}$, we find $R_{\rm FoM}=4.5$, and for the full set of eight shared parameters, $\bm{p}=\{\Omega_{\rm m},\sigma_8,w_0,b_1,A_{\rm IA},\Delta z_s,\Delta z_g,m\}$, we find $R_{\rm FoM}=11.4$. The ratios for all pairs of parameters are listed in Table~\ref{tab:FoM_pairs}. The largest gains are found for the pairs involving $m$ and $\sigma_8$, reflecting the breaking of the degeneracy between $\sigma_8$ and the multiplicative bias, while the smallest are found for the pairs involving $A_{\rm IA}$ and the redshift shifts. These results indicate that adding the joint PDF information can substantially strengthen the constraining power of the $3\times2{\rm PCF}$ analysis, making the joint PDF a powerful complementary probe.
\begin{table}
	\begin{centering}
		\setlength{\tabcolsep}{4pt}
		\begin{tabular}{lccccccc}
			\toprule 
			& $\sigma_8$ & $w_0$ & $b_1$ & $A_{\rm IA}$ & $\Delta z_s$ & $\Delta z_g$ & $m$\tabularnewline
			\midrule 
			$\Omega_{\rm m}$ & $3.07$ & $2.33$ & $2.07$ & $1.40$ & $1.58$ & $1.52$ & $3.12$\tabularnewline
			$\sigma_8$       &        & $3.77$ & $3.69$ & $2.72$ & $2.75$ & $3.03$ & $3.75$\tabularnewline
			$w_0$            &        &        & $3.77$ & $2.04$ & $2.18$ & $2.23$ & $3.65$\tabularnewline
			$b_1$            &        &        &        & $1.71$ & $2.00$ & $2.07$ & $4.38$\tabularnewline
			$A_{\rm IA}$     &        &        &        &        & $1.39$ & $1.34$ & $2.92$\tabularnewline
			$\Delta z_s$     &        &        &        &        &        & $1.38$ & $3.16$\tabularnewline
			$\Delta z_g$     &        &        &        &        &        &        & $3.42$\tabularnewline
			\bottomrule
		\end{tabular}
		\par\end{centering}
	\caption{Ratio of the Figure of Merit of the combined $\mathcal{P}(\delta_g,\kappa_E)+3\times2{\rm PCF}$ analysis to that of the $3\times2{\rm PCF}$ alone, $R_{\rm FoM}^{\alpha\beta}$, for each pair of parameters $(\alpha,\beta)$, after marginalising over all other parameters.}
	\label{tab:FoM_pairs}
\end{table}

\subsection{DALI Forecasts}
\label{sec:DALI}

In this section, we go beyond the linearisation of the parameter response assumed in the Fisher analysis and adopt the derivative approximation for likelihoods \citep[DALI,][]{Sellentin:2014zta}. DALI is designed to capture non-Gaussian parameter posteriors by including higher-order derivatives of the data vector with respect to the model parameters, which allows one to approximate the posterior $P$ beyond the Gaussian approximation. The Fisher approximation used in the previous section assumes that, around the fiducial model, the posterior is a Gaussian in the parameters,
\begin{equation}
	P \simeq N_{0} \exp\left(-\frac{1}{2} F_{\alpha\beta}\, \Delta p^{\alpha} \Delta p^{\beta}\right),
\end{equation}
with normalization constant $N_{0}$, differences between measured and fiducial parameters $\Delta p^{\alpha} = p^{\alpha} - p_{\rm fid}^{\alpha}$, and Fisher matrix $F_{\alpha\beta}$ defined in ~\eqref{eq:Fisher_matrix}. This approximation provides the elliptical contours presented in Figure~\ref{fig:Fisher_cosmo}. However, for observables that depend non-linearly on the cosmological parameters, such as the joint PDF $\mathcal{P}(\delta_g,\kappa_E)$, the posteriors may deviate from a Gaussian, in which case the Fisher matrix can misrepresent both the size and the shape of the credible regions. By including second-order derivatives of the model data vector with respect to the parameters through DALI, we capture the non-Gaussian features of the posteriors and assess the reliability of the Fisher forecasts.

In DALI, the posterior probability is given by
\begin{multline}
	\label{eq:posterior_DALI}
	P = N_{1} \exp\Big(-\frac{1}{2} F_{\alpha\beta}\Delta p^{\alpha} \Delta p^{\beta} - \frac{1}{2} G_{\alpha \beta \gamma}\Delta p^{\alpha}\Delta p^{\beta} \Delta p^{\gamma} \\
	- \frac{1}{8} H_{\alpha\beta\gamma\delta} \Delta p^{\alpha}\Delta p^{\beta}\Delta p^{\gamma}\Delta p^{\delta}+\mathcal O(\Delta p^5)\Big)
\end{multline}
where $G_{\alpha \beta \gamma}$ and $H_{\alpha\beta\gamma\delta}$ are the Flexion and Quarxion higher-order tensors built from data-vector derivatives as follows
\begin{equation}
	G_{\alpha\beta\gamma} = \frac{\partial^2 D_i}{\partial p^{\alpha} \partial p^{\beta}} C_{ij}^{-1} \frac{\partial D_j}{\partial p^{\gamma}}
\end{equation}
\begin{equation}
	H_{\alpha\beta\gamma\delta} = \frac{\partial^2 D_i}{\partial p^{\alpha} \partial p^{\beta}} C_{ij}^{-1} \frac{\partial^2 D_j}{\partial p^{\gamma}\partial p^{\delta}}
\end{equation}

Note that we now need to compute second derivatives of our data vector with respect to the parameters. For $n$ parameters, there are $n(n+1)/2$ distinct derivatives that we need to compute. The computation of the pure and mixed derivatives can be simplified with the following finite-difference approximation
\begin{multline*}
	\frac{\partial^2 f}{\partial x^2} \simeq \frac{1}{h^2} \big[f(x+h) - 2f(x) + f(x-h)\big]\,,\\
	\frac{\partial^2 f}{\partial x\partial y} \simeq \frac{1}{2hk}\big[
	f(x+h, y+k) - f(x+h, y)- f(x, y+k) + 2f(x,y) \big. \\
	\big. \quad -f(x-h, y) - f(x,y-k) +f(x-h, y-k)\big]\,,
\end{multline*}
where $h$ and $k$ are the step sizes $\Delta p$ of the corresponding parameters given in Table~\ref{tab:step_size}. Thus, we only need to compute the data vector for the cases where both parameters are shifted in the positive direction and where both are shifted in the negative direction. These are then combined with the fiducial data vector and the single-parameter shifts already computed for the first-order derivatives of the Fisher matrix.

Once we have the first- and second-order derivatives, we compute the posterior in Eq.~\eqref{eq:posterior_DALI} and sample it with the affine-invariant ensemble Markov Chain Monte Carlo (MCMC) sampler implemented in \textsc{emcee} \citep{Foreman-Mackey:2012any}. No priors are imposed on the cosmological or nuisance parameters, so that the DALI posterior can be compared directly with the Fisher forecast. We initialise the walkers by drawing from the Gaussian Fisher posterior and run the chains until their length exceeds $50$ times the integrated autocorrelation time of every parameter. We use the resulting chain to obtain the marginalised one- and two-dimensional DALI posterior distributions.

\begin{figure}
	\centering
	\includegraphics[width=0.49\textwidth]{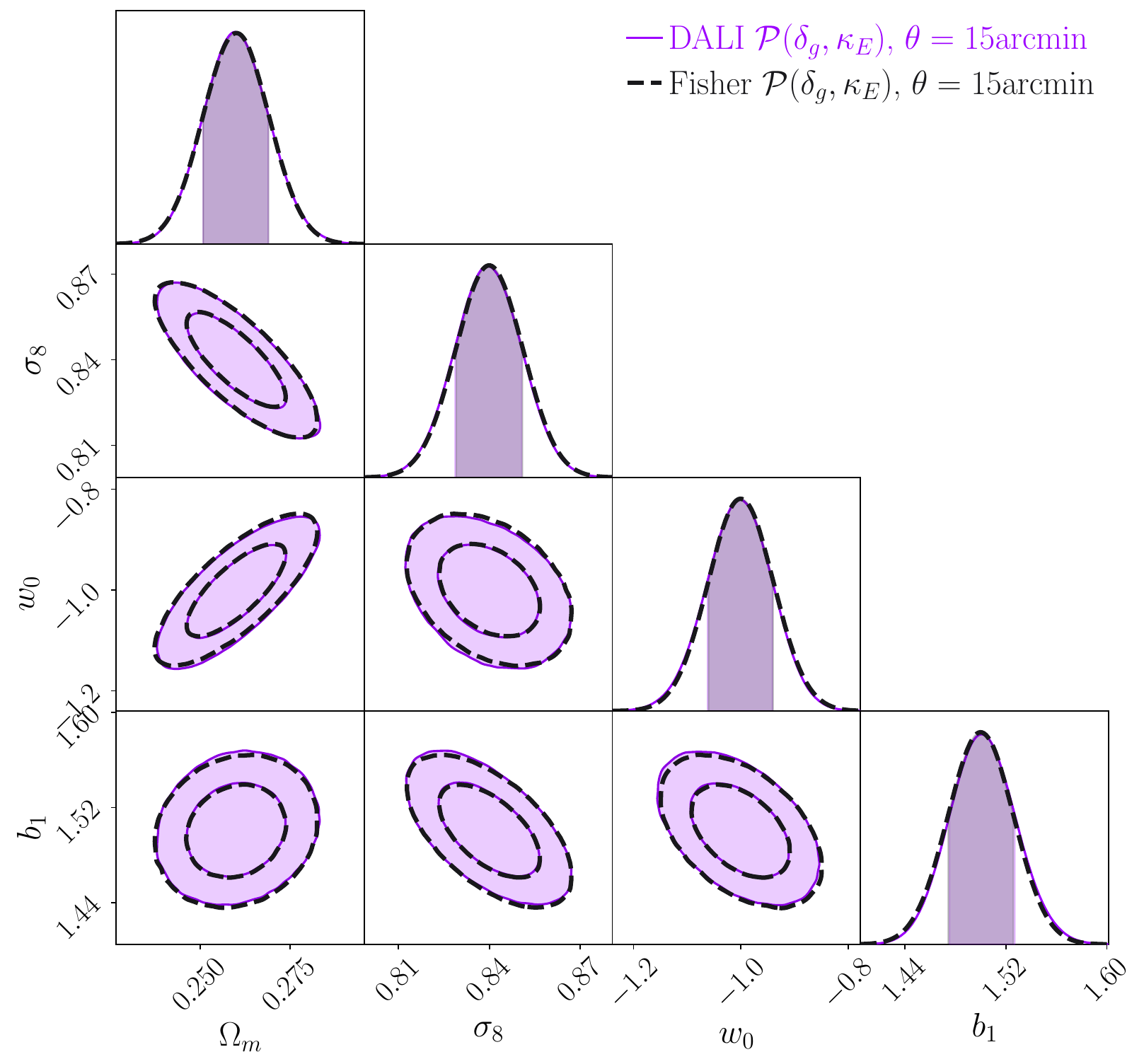}
	\hfill
	\includegraphics[width=0.49\textwidth]{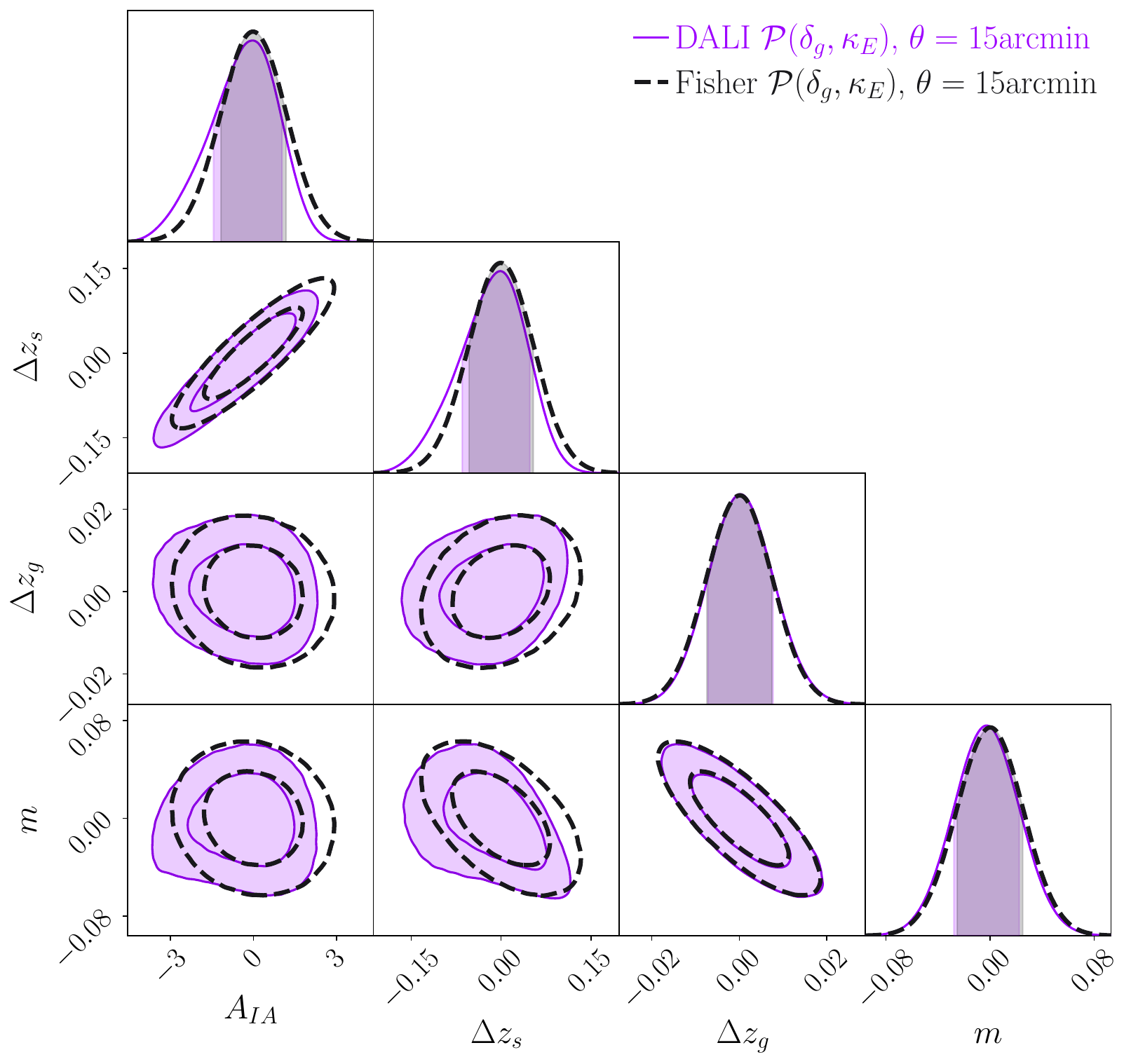}
	\caption{DALI posterior (solid purple contours) and Fisher forecast (dashed black contours) for the joint PDF $\mathcal{P}(\delta_g,\kappa_E)$ alone, for a smoothing scale of $\theta=15\,\mathrm{arcmin}$, using the non-tomographic source sample and tomographic bin 2 of the lens sample. \textit{Left:} constraints on $\{\Omega_{\rm m},\sigma_8,w_0,b_1\}$, with $A_{\rm IA}$, $\Delta z_s$, $\Delta z_g$ and $m$ fixed to their fiducial values. \textit{Right:} constraints on $\{A_{\rm IA},\Delta z_s,\Delta z_g,m\}$, with $\Omega_{\rm m}$, $\sigma_8$, $w_0$ and $b_1$ fixed to their fiducial values.}
	\label{fig:DALI_joint_subsets}
\end{figure}
We compare Fisher and DALI for the joint PDF and two subsets of parameters in Figure~\ref{fig:DALI_joint_subsets}. In the left panel, when only the cosmological parameters and the galaxy bias $\{\Omega_{\rm m},\sigma_8,w_0,b_1\}$ are varied, the DALI and Fisher contours coincide. The posterior is confined to a region only slightly smaller than the finite-difference steps of Table~\ref{tab:step_size}, in which the joint PDF responds linearly to the parameters.
In the right panel, when instead only $\{A_{\rm IA},\Delta z_s,\Delta z_g,m\}$ are varied, the contours still agree for $\Delta z_g$ and $m$, but the DALI posterior becomes asymmetric in the planes involving $A_{\rm IA}$ and $\Delta z_s$. With a single source sample these two parameters are strongly degenerate, and along this degeneracy the posterior extends to values of $A_{\rm IA}$ several times larger than the step, where the response of the joint PDF is no longer linear. When all parameters are varied simultaneously (Figure~\ref{fig:Fisher_single_bin} in Appendix~\ref{app:Fisher_single_bin}), this degeneracy combines with the cosmological parameters, and the Fisher contours extend to unphysically large values. In this case the DALI posterior is much tighter than the Fisher forecast. The reason is that the degeneracy is only exact at linear order. The Fisher matrix contains only first derivatives, which nearly cancel along the degenerate direction, whereas the second derivatives entering $H_{\alpha\beta\gamma\delta}$ do not, so that the quartic term in Eq.~\eqref{eq:posterior_DALI} closes the contours. The Fisher forecast therefore overestimates the uncertainties of the joint PDF alone on the parameters involved in this degeneracy.

The tomographic $3\times2{\rm PCF}$ behaves differently. The correlations between source bins break the degeneracy between $A_{\rm IA}$ and $\Delta z_s$ already at linear order, so its posterior remains in the linear regime and its DALI contours are elliptical (Figure~\ref{fig:Fisher_cosmo}). In the combined analysis, the $3\times2{\rm PCF}$ confines all parameters to the region in which the joint PDF responds linearly, the second-order terms become negligible, and the DALI and Fisher contours coincide. This agreement does not mean that the joint PDF responds linearly in general. It reflects that the $3\times2{\rm PCF}$ removes at linear order the degeneracies that, for the joint PDF alone, are only broken by its non-linear response. 



\section{Conclusions}
\label{sec:conclusions}

In this work, we have extended the theoretical model for the joint PDF of galaxy counts and weak-lensing convergence, $\mathcal{P}(\delta_g,\kappa_E)$, to include the dominant systematic effects of the source sample such as the Kaiser-Squires reconstruction, intrinsic alignments, multiplicative shear bias, and redshift uncertainties in both the lens and source samples. Together with the quadratic galaxy bias and shot-noise model of our previous work \citep{Friedrich:2021xff,Friedrich:2025nao}, this provides a  model of the joint PDF that accounts for the main systematics of a Stage-IV photometric survey.

We validated the model against the CosmoGridV1 simulations. Including the effects of the KS reconstruction and shape noise, the theoretical prediction agrees with the measured joint PDF to approximately $1.3$, $2.6$, $4.5$ and $5.1\%$ within the regions enclosing $12$, $34$, $68$ and $95\%$ of the total probability, respectively. The marginal PDFs show fractional errors below $5\%$ across the bulk of the distributions and the conditional mean, expressed as $1+\langle\delta_g|\kappa_E\rangle$, is recovered to better than $2\%$. Including intrinsic alignments through the NLA model \cite{Barthelemy:2023mer,Castiblanco:2024xnd}, we find a comparable level of agreement, and the theory reproduces the IA-induced change of the convergence PDF measured in the simulations with matching IA amplitude. 

We then studied the sensitivity of the joint PDF to each systematic through its derivatives and through the response of the conditional mean $\langle\delta_g|\kappa_E\rangle$ and the second moments of the distribution. Positive intrinsic alignments reduce the effective lensing efficiency, narrowing the convergence PDF and decreasing the lens-source correlation coefficient, while the slope of the conditional mean remains nearly unchanged, since the responses of the cross-covariance and of the convergence variance largely compensate each other. A shift of the source redshift distribution mainly affects the convergence direction, with a response similar to that of $\Omega_{\rm m}$, and again leaves the conditional mean almost unchanged. In contrast, a shift of the lens redshift distribution modifies both the galaxy clustering marginal and the lens-source correlation, producing a clear change in the slope of the conditional mean, as the convergence variance does not respond. Finally, the multiplicative shear bias acts as a pure rescaling of the convergence, changing the slope of the conditional mean and the reduced cumulants of the convergence while leaving the correlation coefficient unchanged. These distinct signatures are what allow the joint PDF to separate systematic effects that are degenerate in two-point statistics.

We quantified the resulting constraining power with a Gaussian likelihood forecast for a Stage-IV-like survey, marginalising over all systematic parameters. Our main analysis considers a fully tomographic $3\times2$PCF, with four lens and five source bins, combined with the joint PDF restricted to a single lens bin and the non-tomographic source sample. In this setup, adding the joint PDF to the tomographic $3\times2$PCF tightens the constraints on all parameters, improving the Figure of Merit by a factor of $4.5$ for the three cosmological parameters $\{\Omega_{\rm m},\sigma_8,w_0\}$ and of $11.4$ for all eight shared parameters. The largest improvements are found for the amplitude parameters $\{b_1,\sigma_8,m\}$, by factors of $1.7$ to $2.8$, followed by the matter density and dark energy parameters $\{\Omega_{\rm m},w_0\}$, by factors of $1.4$ to $1.9$, and the mean redshift shifts, by $30\%$. These gains arise mainly from breaking the degeneracies between $\sigma_8$, the linear galaxy bias $b_1$ and the multiplicative shear bias $m$ that limit the two-point analysis. For completeness, appendix~\ref{app:Fisher_single_bin} shows that, when both statistics are restricted to a single lens and source bin, the joint PDF alone outperforms the $3\times2$PCF for all parameters except $\Omega_{\rm m}$.

Overall, the joint PDF captures non-Gaussian information that breaks the degeneracies between cosmological and systematic parameters, and its combination with the $3\times2$PCF provides substantially tighter constraints than the two-point analysis alone. Similar gains can be obtained for the combination of the weak lensing convergence PDF and the shear two-point correlation \citep{Mill:inprep}.

\paragraph*{Outlook} Applying the joint PDF to data will require extensions of this work. The impact of baryonic feedback in the theoretical model has to be validated with hydrodynamical simulations designed for Stage-IV surveys, such as FLAMINGO \citep{Helly:2026kti}. More realistic intrinsic-alignment models \citep{LSSTDarkEnergyScience:2025eza}, including a redshift-dependent amplitude should be included along with source clustering. The interplay of all astrophysical systematics, which modify the lensing signal on small scales and may be partially degenerate needs to be assessed. A further ingredient missing from the present model is the effect of massive neutrinos \citep{Boyle:2020bqn}. With these extensions in place, our aim is to prepare the joint PDF for multi-probe analyses of Euclid and LSST data, in combination with the standard $3\times2$PCF.

\acknowledgments

We thank the members of the Euclid Higher-Order Weak Lensing Statistics (HOWLS) team and of the LSST-DESC Higher-Order Statistics topical team for useful discussions. LC thanks Savvas Nesseris, Indira Ocampo and the Instituto de F\'isica Te\'orica (IFT UAM-CSIC), Madrid, for their hospitality and for useful discussions during a visit in which this work was presented. LC also thanks the organisers of the Fourth Workshop on Current Challenges in Cosmology, hosted by Universidad del Valle in Cali, Colombia, in May 2026, for the invitation to present this work and for their generous hospitality. LC, DG and CU were supported by the European Union (ERC StG, LSS\_BeyondAverage, 101075919). DG acknowledges support from the German Academic Exchange Service (DAAD) through a Research Scholarship for Doctoral Candidates, and thanks the Institute of Astronomy, University of Cambridge, for hosting him as a visiting student. CMM acknowledges support from the UK Science and Technology Facilities Council (STFC) grant No. ST/W006790/1. This research was supported by the Munich Institute for Astro-, Particle and BioPhysics (MIAPbP) which is funded by the Deutsche Forschungsgemeinschaft (DFG, German Research Foundation) under Germany´s Excellence Strategy – EXC-2094 – 390783311.

During the preparation of this manuscript, the authors used Anthropic Claude (Opus 5.5 and Fable 5.2) to assist with the \LaTeX{} formatting and to improve the grammar and readability of parts of the text. The plotting scripts for all figures were written by the authors and revised with the assistance of the same models; the authors checked that the plotted quantities match the numerical output. All results and figures were obtained directly from the theoretical predictions and simulation measurements described in the text. The authors reviewed and edited all AI-assisted content and take full responsibility for the scientific content of this work.

All figures were produced in Python using the Matplotlib \cite{Hunter:2007} and NumPy \cite{harris2020array} libraries.

\appendix

\section{$3\times2$-point correlation functions}
\label{app:3x2pt}

The $3\times2$-point correlation function ($3\times2$PCF) analysis combines the two-point statistics of cosmic shear, galaxy clustering, and galaxy-galaxy lensing. For a tomographic analysis, these observables are measured between different combinations of lens and source redshift bins. In this appendix, we summarise the theoretical modelling adopted for these three observables, which we compute with \textsc{pyccl} \citep{LSSTDarkEnergyScience:2018yem} using the non-linear matter power spectrum $P_{\rm NL}(k,z)$.

\subsection{Shear two-point correlation function}

The weak-lensing shear is a spin-2 complex field defined as
\begin{equation}
	\gamma(\bm{\theta}) = \gamma_1(\bm{\theta}) + i\gamma_2(\bm{\theta})\,,
\end{equation}
where $\gamma_1$ and $\gamma_2$ are the two Cartesian components of the shear. For a pair of galaxies separated by an angular distance $\theta$, it is convenient to rotate the shear into its tangential and cross components, $\gamma_{\rm t}$ and $\gamma_{\times}$, with respect to the separation vector. The two shear correlation functions are then defined as
\begin{equation}
	\xi_{\pm}^{ij}(\theta) = \left\langle \gamma_{\rm t}^{i}\gamma_{\rm t}^{j} \right\rangle(\theta) \pm \left\langle \gamma_{\times}^{i}\gamma_{\times}^{j} \right\rangle(\theta)\,,
\end{equation}
where $i$ and $j$ denote source redshift bins. Assuming statistical isotropy, the tomographic shear correlation functions can be expressed in terms of the convergence angular power spectrum as
\begin{align}
	\xi_{+}^{ij}(\theta) &= \int_0^{\infty} \frac{{\rm d}\ell \, \ell}{2\pi}\, J_0(\ell\theta)\, C_{\kappa\kappa}^{ij}(\ell)\,, \\
	\xi_{-}^{ij}(\theta) &= \int_0^{\infty} \frac{{\rm d}\ell \, \ell}{2\pi}\, J_4(\ell\theta)\, C_{\kappa\kappa}^{ij}(\ell)\,,
\end{align}
where $J_n$ denotes the Bessel function of the first kind of order $n$. In the Limber approximation, the convergence angular power spectrum is obtained by projecting the three-dimensional non-linear matter power spectrum,
\begin{equation}
	C_{\kappa\kappa}^{ij}(\ell) = \int_0^{\chi_{\rm H}} {\rm d}\chi \, \frac{w_{\kappa}^{i}(\chi)\, w_{\kappa}^{j}(\chi)}{\chi^2}\, P_{\rm NL}\!\left(k=\frac{\ell+1/2}{\chi}, z(\chi) \right),
\end{equation}
where $\chi_{\rm H}$ is the comoving horizon distance and $w_{\kappa}^{i}$ is the lensing kernel of source bin $i$ defined in Eq.~(\ref{eq:weak_lensing_kernel}).

\subsection{Galaxy clustering}

The angular galaxy clustering correlation function between lens bins $i$ and $j$ is given by
\begin{equation}
	\xi_{gg}^{ij}(\theta) = \int_0^{\infty} \frac{{\rm d}\ell \, \ell}{2\pi}\, J_0(\ell\theta)\, C_{gg}^{ij}(\ell)\,.
\end{equation}
In the Limber approximation, and assuming a linear galaxy-bias relation, the corresponding angular power spectrum is
\begin{equation}
	C_{gg}^{ij}(\ell) = \int_0^{\chi_{\rm H}} {\rm d}\chi \, \frac{b_i b_j\, w_g^i(\chi)\, w_g^j(\chi)}{\chi^2}\, P_{\rm NL}\!\left(k=\frac{\ell+1/2}{\chi},z(\chi)\right),
\end{equation}
where $w_g^i(\chi)=n_g^i(z)\,{\rm d}z/{\rm d}\chi$ is the normalised redshift distribution of lens bin $i$, and $b_i$ the galaxy bias of lens bin $i$, given in Table~\ref{tab:bias}.

\subsection{Galaxy--galaxy lensing}

Galaxy--galaxy lensing measures the cross-correlation between the projected density of foreground lens galaxies and the weak-lensing shear of background source galaxies. The corresponding observable is the mean tangential shear around lens galaxies,
\begin{equation} 
	\gamma_{\rm t}^{ij}(\theta) = \int_0^{\infty} \frac{{\rm d}\ell \,\ell}{2\pi}\, J_2(\ell\theta)\, C_{g\kappa}^{ij}(\ell)\,,
\end{equation}
where $i$ labels the lens bin and $j$ the source bin. The galaxy--convergence cross-power spectrum is
\begin{equation}
	C_{g\kappa}^{ij}(\ell) = \int_0^{\chi_{\rm H}} {\rm d}\chi \, \frac{b_i\, w_g^i(\chi)\, w_{\kappa}^j(\chi)}{\chi^2}\, P_{\rm NL}\!\left(k=\frac{\ell+1/2}{\chi}, z(\chi) \right).
\end{equation}

Redshift uncertainties enter all three observables through the shifted redshift distributions in the kernels $w_g^i$ and $w_\kappa^j$, as described in Section~\ref{sec:redshift_uncertainties}, and the multiplicative shear bias rescales the shear correlation functions and the tangential shear as described in Section~\ref{sec:Fisher_Analysis}.

\begin{figure*}
	\centering
	\includegraphics[width=\textwidth]{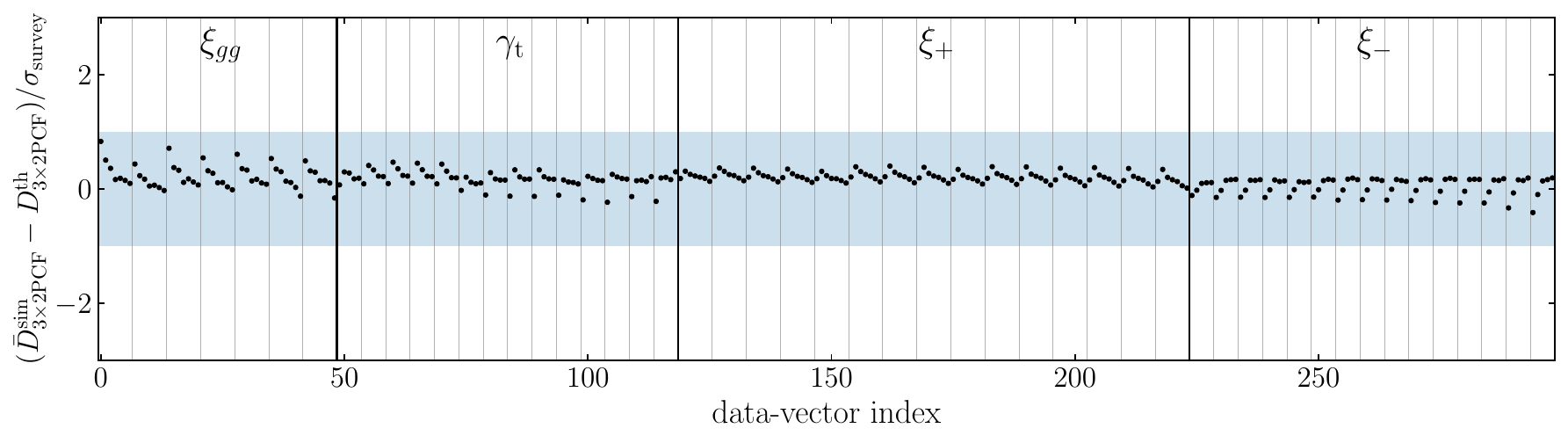}
	\caption{Difference between the mean of the simulated $3\times2$PCF data vectors and the theoretical prediction, normalised by the standard deviation expected for a survey area of $2000\,{\rm deg}^2$, for galaxy clustering $\xi_{gg}$, galaxy--galaxy lensing $\gamma_{\rm t}$, and the shear correlation functions $\xi_+$ and $\xi_-$. Thick vertical lines separate the different statistics and thin lines the tomographic bin combinations, within which the angular bins are ordered by increasing scale. The blue band shows the $1\sigma$ region.}
	\label{fig:3x2pt_residuals}
\end{figure*}

We validate the $3\times2$PCF model against the CosmoGridV1 simulations in Figure~\ref{fig:3x2pt_residuals}, which shows the difference between the mean of the simulated data vectors and the theoretical prediction, normalised by the expected uncertainty for a survey area of $2000\,{\rm deg}^2$, for all the tomographic bin combinations and scales entering the analysis. 

\section{Additional parameter derivatives}
\label{app:More_derivatives}

In this appendix we show the derivatives of the joint PDF with respect to the intrinsic-alignment amplitude $A_{\rm IA}$ and the multiplicative shear bias $m$, which are discussed in Section~\ref{sec:Modelling_Observational_Systematics} but not shown in the main text. They are computed with the finite-difference scheme of Eq.~(\ref{eq:derivative}), for lens bin 2, the non-tomographic source sample and a smoothing scale of $\theta=15\,$arcmin.

\begin{figure}
	\centering
	\begin{minipage}{0.49\textwidth}
		\centering
		\includegraphics[width=\linewidth]{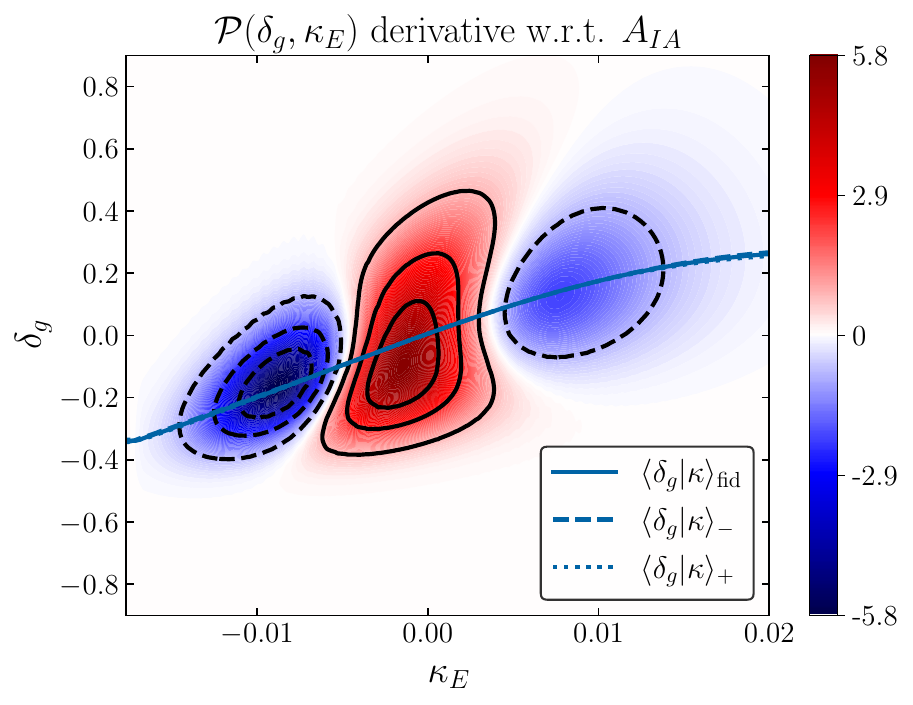}
	\end{minipage}\hfill
	\begin{minipage}{0.49\textwidth}
		\centering
		\includegraphics[width=\linewidth]{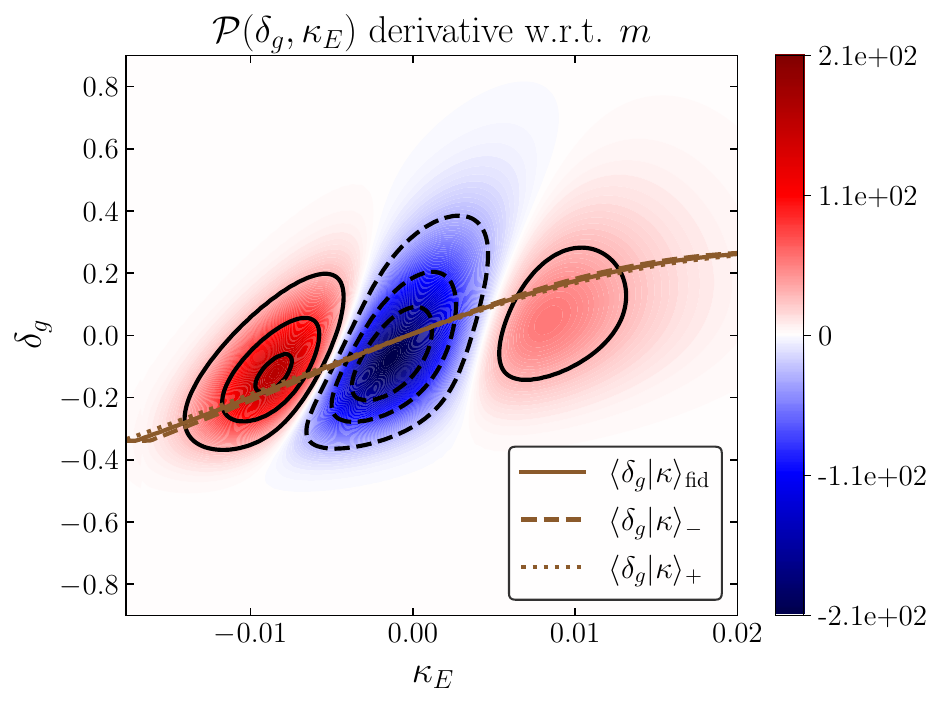}
	\end{minipage}
	\caption{Derivatives of the joint PDF, $\mathcal{P}(\delta_g,\kappa_E)$, with respect to the intrinsic-alignment amplitude, $A_{\rm IA}$ (left), and the multiplicative shear bias, $m$ (right), for a smoothing scale of $\theta=15.0\,$arcmin. The colour bars show the value of the derivative. The conditional mean $\langle\delta_g\mid\kappa_E\rangle$ is also shown for the fiducial model (solid line) and for the negative and positive steps (dashed and dotted lines, respectively) used to compute the derivatives, $A_{\rm IA}=\pm0.5$ and $m=\pm 0.05$.}
	\label{fig:Joint_CosmoGrid_derivative_IA}
\end{figure}

Both parameters act mainly along the convergence direction and leave the galaxy-density marginal unchanged. Increasing $A_{\rm IA}$ narrows the convergence PDF, which gives a positive derivative in the central region of the joint PDF and a negative one in the tails (left panel). A positive $m$ rescales the convergence and broadens the joint PDF along the same direction, producing the opposite pattern (right panel).

\section{Fisher forecast in the simplified setup}
\label{app:Fisher_single_bin}

In this appendix we discuss the simplified setup introduced in Section~\ref{sec:Fisher_Analysis}, in which both statistics use the non-tomographic source sample and tomographic bin 2 of the lens sample. The $3\times2{\rm PCF}$ data vector then reduces to the auto-correlation of the lens bin, $\xi_{gg}$, the tangential shear of the non-tomographic sources around these lenses, $\gamma_{\rm t}$, and the shear auto-correlations $\xi_\pm$ of the non-tomographic sample, with the same angular bins as in the tomographic analysis, covering $\theta\in[26.2,214]\,$arcmin. The parameter set is $\{\Omega_{\rm m},\sigma_8,w_0,b_1,A_{\rm IA},\Delta z_s,\Delta z_g,m\}$, with no additional parameters to marginalise over, since a single lens bin and a single source sample are used.

\begin{figure*}
	\centering
	\includegraphics[width=\textwidth]{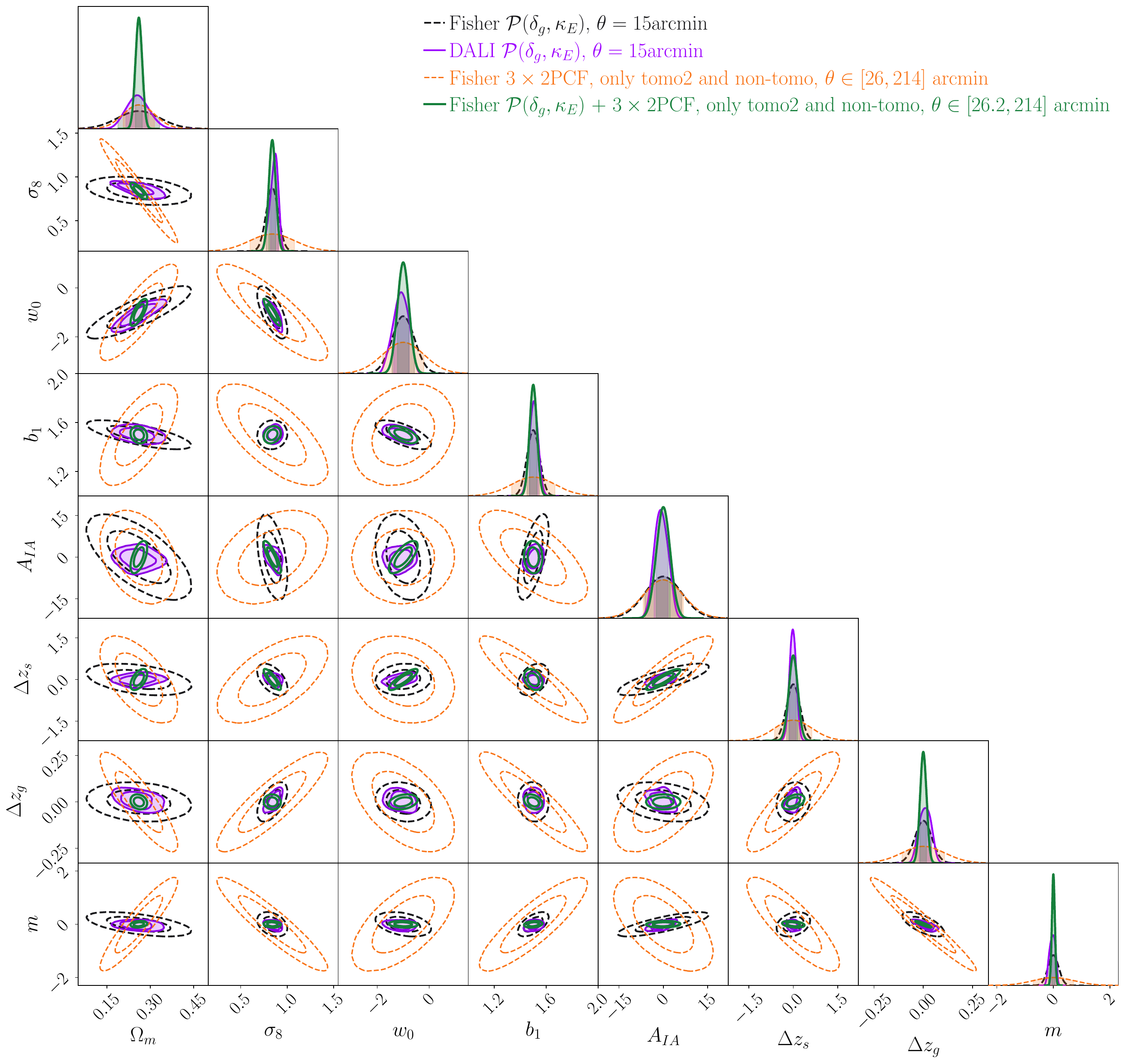}
	\caption{Constraints for the simplified setup, in which both statistics use the non-tomographic source sample and tomographic bin 2 of the lens sample. We show the Fisher forecast for the joint PDF $\mathcal{P}(\delta_g,\kappa_E)$ at a smoothing scale of $\theta=15\,$arcmin (black dashed), the corresponding DALI forecast (purple solid, shaded), the Fisher forecast for the $3\times2{\rm PCF}$ with $\theta\in[26.2,214]\,$arcmin (orange dashed) and the Fisher forecast for the combination of the joint PDF and the $3\times2{\rm PCF}$ (dark green solid). The inner and outer contours correspond to the $1\sigma$ and $2\sigma$ levels, and the diagonal panels show the marginalised one-dimensional posteriors.}
	\label{fig:Fisher_single_bin}
\end{figure*}

Figure~\ref{fig:Fisher_single_bin} shows the Fisher contours from the joint PDF $\mathcal{P}(\delta_g,\kappa_E)$ for a smoothing scale of $\theta=15\,\mathrm{arcmin}$, from the $3\times2{\rm PCF}$ and from their combination, together with the DALI contours for the joint PDF. Throughout this appendix, we compare the statistics through the ratios of their marginalised $1\sigma$ uncertainties on each parameter. In this setup, the joint PDF alone provides tighter constraints than the $3\times2{\rm PCF}$ on all parameters except $\Omega_{\rm m}$, by factors of $\{3.69,1.84,3.49,1.09,2.75,2.54,3.85\}$ for $\{\sigma_8,w_0,b_1,A_{\rm IA},\Delta z_s,\Delta z_g,m\}$, respectively.

The largest gains are obtained for $m$, $\sigma_8$ and $b_1$. With a single source and lens bin, the two-point functions are mainly sensitive to the amplitude of the signals, so that $\sigma_8$, $b_1$ and $m$ are strongly degenerate. The joint PDF breaks these degeneracies through its non-Gaussian shape. Only $\Omega_{\rm m}$ is better constrained by the $3\times2{\rm PCF}$, by a factor of $1.35$. For the joint PDF, $\Omega_{\rm m}$ is degenerate with the lens redshift shift, as $\Omega_{\rm m}$ changes the growth factor and the comoving distance at a given redshift, while $\Delta z_g$ changes the redshift at which the lens sample is observed. Both therefore modify the amplitude and the physical scale of the clustering signal, resulting in very similar derivatives of $\mathcal{P}(\delta_g)$ and of the conditional mean (Fig.~\ref{fig:marginal_derv}). With a single smoothing scale, the joint PDF cannot separate them, while the $3\times2{\rm PCF}$ breaks this degeneracy through the angular dependence of the correlation functions.

Combining the two statistics improves the constraints on all parameters with respect to the $3\times2{\rm PCF}$, by factors of $\{4.7,6.5,3.6,5.9,2.9,4.2,6.7,14.1\}$ for $\{\Omega_{\rm m},\sigma_8,w_0,b_1,A_{\rm IA},\Delta z_s,\Delta z_g,m\}$, respectively. This gain arises from the different orientations of the contours of the two statistics in most parameter planes.

\section{Parametrisation of the tomographic source bins}
\label{app:tomo_params}

The joint PDF uses the non-tomographic source sample, while the tomographic $3\times2{\rm PCF}$ uses five source bins, each with its own redshift shift and multiplicative bias. To combine the two statistics, we express the non-tomographic parameters in terms of the tomographic ones as
\begin{equation}
	\label{eq:tomo_weights}
	\tilde p_i=\sum_{k=1}^5 w_{i,k}\,p_{i,k}\,,
\end{equation}
where $i$ labels the parameter, $\tilde p_i\in\{\Delta z_s,m\}$, $p_{i,k}$ is its value in tomographic bin $k$ and $w_{i,k}$ are the corresponding weights. For the redshift shifts, the weights are the galaxy fractions in each bin, $w_{\Delta z_s,k}=f_k=0.2$, while for the multiplicative bias they also account for the lensing signal of each bin, $w_{m,k}=f_k\,\langle\kappa_k\kappa\rangle/\langle\kappa^2\rangle$, where $\kappa_k$ and $\kappa$ are the convergence fields of bin $k$ and of the non-tomographic sample, smoothed at the scale of the joint PDF. This gives $w_{m,k}=\{0.074,0.147,0.203,0.256,0.320\}$, reflecting the increase of the lensing signal with source redshift.

We treat $\tilde p_i$ as parameters shared by both statistics and use Eq.~(\ref{eq:tomo_weights}) to replace the parameters of the first bin,
\begin{equation}
	p_{i,1}=\frac{1}{w_{i,1}}\left(\tilde p_i-\sum_{k=2}^5 w_{i,k}\,p_{i,k}\right)\,,
\end{equation}
so that the independent parameters are $\tilde p_i$ and the four remaining shifts and multiplicative biases, $\{\Delta z_{s,2},\Delta z_{s,3},\Delta z_{s,4},\Delta z_{s,5},m_2,m_3,m_4,m_5\}$, over which we marginalise. The corresponding derivatives of the tomographic $3\times2{\rm PCF}$ data vector $\bm{D}$ follow from the chain rule,
\begin{align}
	\frac{\partial \bm{D}}{\partial \tilde p_i} &= \frac{1}{w_{i,1}}\frac{\partial \bm{D}}{\partial p_{i,1}}\,, \\
	\frac{\partial \bm{D}}{\partial p_{i,k}}\bigg|_{\tilde p_i} &= \frac{\partial \bm{D}}{\partial p_{i,k}} - \frac{w_{i,k}}{w_{i,1}}\frac{\partial \bm{D}}{\partial p_{i,1}}\,, \quad k=2,\dots,5\,.
\end{align}
The derivatives on the right-hand side are those of the standard tomographic analysis, in which the parameters of the five bins are independent.

\bibliographystyle{jsty3-author}
\bibliography{main}

\end{document}